\documentclass[%
 reprint,
superscriptaddress,
nofootinbib, 
 amsmath,amssymb,
 pra
]{revtex4-2}

\usepackage{graphicx}
\usepackage{dcolumn}

\usepackage[utf8]{inputenc} 
\usepackage[T1]{fontenc}    
\usepackage{hyperref}       
\usepackage{url}            
\usepackage{booktabs}       
\usepackage{amsfonts}       
\usepackage{nicefrac}       
\usepackage{microtype}      
\usepackage{xcolor}         
\usepackage{graphicx}
\usepackage{amsmath,amssymb}
\usepackage[version=4]{mhchem}
\usepackage[normalem]{ulem}
\usepackage{braket}
\usepackage{bm} %
\usepackage{listings}
\usepackage[bbgreekl]{mathbbol} %
\usepackage{subcaption}
\usepackage{enumitem}
\usepackage{multirow}

\definecolor{codegreen}{rgb}{0,0.6,0}
\definecolor{codegray}{rgb}{0.5,0.5,0.5}
\definecolor{codepurple}{rgb}{0.58,0,0.82}
\definecolor{backcolour}{rgb}{0.95,0.95,0.92}

\lstdefinestyle{mystyle}{
  backgroundcolor=\color{backcolour}, commentstyle=\color{codegreen},
  keywordstyle=\color{magenta},
  numberstyle=\tiny\color{codegray},
  stringstyle=\color{codepurple},
  basicstyle=\ttfamily\footnotesize,
  breakatwhitespace=false,         
  breaklines=false,                 
  captionpos=b,                    
  keepspaces=true,                 
  numbers=left,                    
  numbersep=1pt,                  
  showspaces=false,                
  showstringspaces=false,
  showtabs=false,                  
  tabsize=1,
  columns=fixed,
  basicstyle=\fontsize{7pt}{8 pt}\selectfont,
}

\usepackage[most]{tcolorbox}
\tcbuselibrary{listings}

\definecolor{cordelrule}{HTML}{2F4F3E}
\definecolor{promptfill}{HTML}{F5F6F4}
\definecolor{replyfill}{HTML}{EDF5EF}
\definecolor{cordelkw}{HTML}{1F4E79}
\definecolor{cordelstr}{HTML}{7A3E00}

\lstdefinestyle{cordel}{%
  language=Python,basicstyle=\ttfamily\scriptsize,breaklines=true,
  columns=fullflexible,keepspaces=true,showstringspaces=false,
  keywordstyle=\color{cordelkw}\bfseries,stringstyle=\color{cordelstr},
  aboveskip=3pt,belowskip=1pt,xleftmargin=0pt}

\newtcolorbox{promptbox}{enhanced,sharp corners,arc=2pt,
  colback=promptfill,colframe=cordelrule,boxrule=0.5pt,
  left=7pt,right=7pt,top=6pt,bottom=6pt}
\newtcolorbox{replybox}{enhanced,sharp corners,arc=2pt,
  colback=replyfill,colframe=cordelrule,boxrule=0.5pt,
  left=7pt,right=7pt,top=6pt,bottom=6pt}

\newcommand{\clabel}[1]{\textbf{#1}\par\vspace{1pt}}
\newcommand{\csub}[1]{\vspace{5pt}\textit{\underline{#1}}\par\vspace{1pt}}

\usepackage{caption}

\begin{document}  
 \title{Interpretable AI for Physics-Constrained Reduced Density Matrix Functional Discovery}
\author{Alexandre de Camargo}
\thanks{These authors contributed equally to this work.}
\affiliation{Department of Chemistry \& Chemical Biology, McMaster University, Hamilton, ON Canada}
\author{Isaac L. Huidobro-Meezs}
\thanks{These authors contributed equally to this work.}
\affiliation{Department of Chemistry \& Chemical Biology, McMaster University, Hamilton, ON Canada}

\author{Eloy Ramos-Cordoba}
\affiliation{Institute for Advanced Chemistry of Catalonia (IQAC), CSIC,  Barcelona, Spain}

\author{Mauricio Rodr\'iguez-Mayorga}
\affiliation{Laboratoire de Physique Th\'eorique, CNRS, Universit\'e de Toulouse, UPS, Toulouse, France.}

\author{Rodrigo A. Vargas-Hernández}
\affiliation{Department of Chemistry \& Chemical Biology, McMaster University, Hamilton, ON Canada}
\affiliation{School of Computational Science \& Engineering, McMaster University, Hamilton, ON  Canada}
\affiliation{Brockhouse Institute for Materials Research, McMaster University, Hamilton, ON Canada}
\email{vargashr@mcmaster.ca}
 \begin{abstract}

Quantum simulations of molecules and materials are becoming increasingly important in chemistry, physics, and materials science. Cost-effective methods that accurately capture electronic correlation effects are essential for describing systems with industrial and technological applications, such as catalysts and functional materials. Recently, reduced density matrix functional theory (RDMFT) has emerged as a promising approach for treating correlated systems, especially within the natural orbital functional (NOF) approximation. However, despite recent developments, accurately capturing all the electronic correlation effects remains an open challenge. To address this, we leverage parametrizations of the two-body reduced density matrix (2-RDM) based on NO occupation numbers, and develop two interpretable AI approaches, namely, large language model guided program search with CORDEL and ii) a symbolic regression protocol, named SyNOF. Both approaches aim to learn expressions for selected channels of the spin-summed two-particle cumulant and allow physical constraints during the search. By applying this framework to simple benchmarks, we find expressions for the 2-RDM coinciding with previously developed NOF. We discuss the current state of both approaches and their limitations, as well as future developments in both areas.

 \end{abstract}

\maketitle
\section{Introduction}
Physical simulations of matter often rely on analytical relationships to describe empirical trends and physical behavior, traditionally derived from data or physical principles. This need has motivated the development of interpretable artificial intelligence (AI) approaches, such as symbolic regression (SR)~\cite{makke2024interpretable} and, more recently, large language model (LLM)~\cite{ramos2025review,romera2024mathematical,novikov2025alphaevolve,liu2024evolution}-guided search coupled with agentic frameworks~\cite{zou2025agente,m2024augmenting,boiko2023autonomous,wan2025loongflow,georgiev2025mathematical}. In computational chemistry, SR has been applied across a broad range of problems, including density functional theory (DFT)~\cite{Gastegger2019,SymbolicDFT,riedmiller2026parametrisation,kono2026improving}, the $GW$ approximation~\cite{pant2026electron}, and kinetic-energy density functionals~\cite{mitchell2024kinetic,rodriguez2024physics,mitchell2026benefits}. SR has also been used to develop interpretable force fields~\cite{hernandez2019fast,hernandez2023generalizability,burlacu2023symbolic}. In the past year, searching frameworks, powered by LLMs, have emerged as an alternative tool in electronic structure theory \cite{duston2026agentic,adhikari2026agentic,hagai2026llm}. 

DFT is the primary workhorse of computational materials science~\cite{teale2022dft}. However, standard DFT-based approaches can struggle to describe static and, in some cases, dynamic correlation effects accurately \cite{cohen2012challenges,wang2024correlation,mentel2014density}. In contrast, correlated wavefunction methods can capture these effects more systematically, but typically at a substantially higher computational cost. In this context, Reduced Density Matrix Functional Theory (RDMFT), in which the fundamental variable is the first-order reduced density matrix (1-RDM), provides an appealing route toward more cost-effective electronic-structure methods. Because the 1-RDM contains more information than the electronic density alone, it offers a richer foundation for constructing approximate energy functionals. Since the total electronic energy can be expressed exactly in terms of the two-body reduced density matrix (2-RDM), the central challenge in RDMFT is therefore to construct approximations to the 2-RDM as a functional of the 1-RDM. Although this problem has been studied since the 1960s, systematically and physically consistent reconstruction of the 2-RDM remains difficult, primarily because of the \(N\)-representability problem~\cite{PureNrep2RDM,CompleteNRepConditions}: the reconstructed reduced density matrices must correspond to an admissible \(N\)-electron wavefunction.

Over the past two decades, RDMFT approximations based on the natural orbital functional (NOF) have made great progress~\cite{PirisNOF}. In the NOF approximations considered here, the 2-RDM matrix elements in the natural-orbitals basis are reconstructed as functions of the occupation numbers (ONs) alone; the total energy then depends on both the ONs and the orbitals, which enter through these matrix elements and the electronic integrals. The dependence on fractional ONs enables NOFs to capture static correlation effects, characteristic of strongly correlated systems, and, depending on the chosen reconstruction, varying degrees of dynamic correlation~\cite{RDMFTBookPernal2016}. These reconstruction strategies typically enforce selected necessary \(N\)-representability conditions, while the consequences of imposing higher-order constraints remain comparatively less explored. The \(N\)-representability problem has been central to RDMFT since its early development~\cite{mazziottiBookRDM}, as insufficiently constrained approximations may yield unphysical RDMs and energies below the exact ground-state value. Physically admissible reduced density matrices must satisfy appropriate \((p,q)\)-positivity conditions~\cite{CompleteNRepConditions}, which have previously been enforced through approaches such as semidefinite programming~\cite{QMBTfrom2RDM_Mazzioti}.

Developing transferable and computationally practical reconstructions of individual 2-RDM elements that satisfy the required physical constraints remains challenging, making their parametrization a natural target for interpretable AI frameworks. Furthermore, in electronic-structure theory, predictive accuracy alone is not sufficient: candidate functionals must also respect the physical constraints that define an admissible reduced density matrix, and variational stability must be addressed to yield a useful functional form. This motivates a physics-constrained view of functional discovery, in which interpretable AI search frameworks are coupled to exact conditions, representability requirements, and physically motivated objectives. Approaches that scored candidates primarily through fitting error showed that models capable of genuine improvement could also exploit nonphysical shortcuts to optimize the benchmark~\cite{duston2026agentic}. Subsequent work therefore introduced explicit screening against exact conditions and physical norms before evaluating candidate expressions~\cite{adhikari2026agentic}. For RDMFT, this issue is particularly consequential because an apparently accurate parametrization of the 2-RDM may nevertheless violate \(N\)-representability and therefore fail to correspond to any physical \(N\)-electron state.

In this work, we introduce two interpretable AI frameworks for parameterizing the 2-RDM within the NOF representation: (i) CORDEL and (ii) SyNOF. CORDEL is a physics-constrained agentic program-search framework in which an LLM proposes candidate functional forms, whereas SyNOF provides an independent symbolic-regression-based search strategy. The two approaches share neither code paths, operator sets, nor proposal mechanisms. Consequently, a functional form independently recovered by both methods provides evidence that the discovered relationship is supported by the reference data rather than being an artifact of a particular search procedure. We validate the resulting expressions by reconstructing the total energy directly from the recovered symbolic forms. Finally, we investigate the enforcement of positivity conditions through alternative loss formulations and discuss extensions of the framework toward semidefinite-programming-based constraints.

In the following, we briefly introduce the general background of RDMFT in Section~\ref{sec:rdmft}. Sections~\ref{sec:ai_method} and~\ref{sec:synof} describe the two interpretable AI approaches developed in this work: code generation with CORDEL and symbolic regression with SyNOF for the discovery of RDM functionals subject to $N$-representability constraints. Results are presented in Section~\ref{sec:results}.

\section{Theoretical Methods}\label{sec:theoretical_methods}
\subsection{Reduced Density Matrix Functional Theory}\label{sec:rdmft}
RDMFT takes advantage of the fact that the total electronic energy ($E$) solely depends on the second-order reduced density matrix (2-RDM, $^2D$) and the 2-electron reduced Hamiltonian matrix ($^2K$) as ~\cite{ContractedSchro,QMBTfrom2RDM_Mazzioti}
\begin{equation}
    E=\frac{1}{2}\sum_{ijkl}\ ^2K^{ij}_{kl}\  ^2D^{ij}_{kl}=\frac{1}{2}\text{Tr}\left(^2K\ ^2D\right), \label{eqn:energy}
\end{equation}
with
\begin{align}
        &^2D_{kl}^{ij}= \langle \psi|a^\dagger_i a^\dagger_j a_l a_k|\psi\rangle,  \label{eqn:2rdm} \\ 
         &^2K^{ij}_{kl}=\frac{1}{N-1}\left(h_{ik}\delta_{jl} +h_{jl}\delta_{ik} \right)+\langle ij|kl \rangle,\label{eqn:2k}
 \end{align}
where $\phi$ are molecular orbitals, 
\begin{equation}
    h_{ij}= \int d{\bf r}_1 \; \phi^*_{i}({\bf r}_1) \left(-\frac{1}{2}\nabla^2_{{\bf r}_1}-\sum_A\frac{Z_A}{r_{1A}} \right) \phi_j({\bf r}_1),
    \label{eq:h}
\end{equation}
and
\begin{equation}
\langle ij|kl\rangle = \int d{\bf r}_1d{\bf r}_2 \; \phi^*_i({\bf r}_1)\phi^*_j({\bf r}_2)\frac{1}{r_{12}} \phi_k({\bf r}_1)\phi_l({\bf r}_2).
\label{eq:eri}
\end{equation}

Since we are considering the non-relativistic Hamiltonian, the spin-free 2-RDM ($\Gamma$) is sufficient to yield the total energy of the system \cite{RDMFTBookPernal2016,EfficientComp2RDM}
\begin{equation}
    E=\sum_{pq}h_{pq}\gamma_{pq}+\frac{1}{2}\sum_{pqrs}\langle pr|qs\rangle\Gamma_{pq,rs}
    \label{eq:total_energy}
\end{equation}
where the indices $p,q,r,s$ are reserved for molecular spatial orbitals, and the one- and two-body integrals $h_{pq}$ and $\langle pr|qs\rangle$ are Eqs.~\eqref{eq:h}--\eqref{eq:eri}, replacing spin-orbitals with spatial orbitals. $\gamma_{pq}$ corresponds to elements of the spin-free 1-RDM in terms of spatial molecular orbitals
\begin{equation}
    \gamma_{pq}=\langle\psi|\sum_\sigma a^\dagger_{p\sigma}a_{q\sigma}|\psi\rangle
    \label{eq:gamma}
\end{equation}
and $\Gamma_{pq,rs}$ elements of the spin-free 2-RDM
\begin{equation}
\Gamma_{pq,rs}=\langle\psi|\sum_{\sigma,\sigma'}a^\dagger_{p\sigma}a^\dagger_{r\sigma'}a_{s\sigma'}a_{q\sigma}|\psi\rangle.
\label{eq:Gamma}
\end{equation}

The construction of the 2-RDM thus becomes an attractive task as it allows one to compute $E$ without requiring the full wavefunction. Early developments employed variational approaches to approximate the 2-RDM, which rapidly led to the requirement of $N$-representability to avoid obtaining energies below those of the exact wavefunction \cite{mazziottiBookRDM}. $N$-representability conditions ensure that the 2-RDM corresponds to a physical $N$-electron system and can be expressed as a linear system of inequalities on the 2-RDM, but verifying them in full involves an $N$-electron eigenvalue problem~\cite{QMBTfrom2RDM_Mazzioti}. More relaxed conditions, known as the $(p,q)$-positivity conditions~\cite{mazziottiBookRDM}, are used instead to approximate it. 
For example, the $(2,2)$-positivity conditions, also known as $D,\,Q,\,G$ conditions, can be written solely in terms of the 2-RDM, providing straightforward verification for methods that construct the 2-RDM, and have been shown to drastically improve the energy predictions~\cite{RealizationQChemSemidefiniteProg,QMBTfrom2RDM_Mazzioti}; they have been imposed variationally by semidefinite programming techniques~\cite{QMBTfrom2RDM_Mazzioti}. In the ensemble formulation, the complete \(N\)-representability conditions can be expressed as a family of linear inequalities on the 2-RDM. Higher-order restrictions, such as the $(2,3)$~\cite{T1T2} and $(2,4)$-positivity conditions~\cite{CompleteNRepConditions}, can also be imposed. These conditions are necessary, but not sufficient, for $N$-representability. Of these, we retain the $D$ condition, which, for the spin-free representation, reads
\begin{equation}
    D_{(pr),(qs)}=\tfrac{1}{2}\Gamma_{pq,rs};\ \  D\succeq 0
    \label{eq:conditions}
\end{equation}
where $D$ is the pair-normalized 2-RDM arranged as a matrix with composite row index $(pr)$ and column index $(qs)$, and $D \succeq 0$ means $D$ is positive semidefinite.Additionally, the 2-RDM must satisfy the trace condition ${\rm Tr}\,\Gamma = \sum_{pq}\Gamma_{pp,qq} = N(N-1)$.\\

Within RDMFT, the use of NO functionals \cite{PirisNOF,BenchmarkRDMFT,PirisGlobalMethod} has gained traction in recent years. These methods aim to reconstruct the 2-RDM in the NO basis ($\phi_p$) in terms of ONs ($n_p$), taken throughout as the occupation per spin, so that $\gamma_{pq} = 2 n_p \delta_{pq}$ with $0\leq n_p\leq1$, and $\sum_pn_p=N/2$~\cite{donof,softmaxoccnumb:jcp:2024}. NOFs 
usually optimize NOs using techniques like orbital rotations and the associated ONs for the basis~\cite{OrbOptimization}. 

In particular, Piris' Natural Orbital Functionals (PNOFs) are based on the ensemble N-representability conditions and are written in terms of the Coulomb, exchange, and time-inversion integrals, $J$, $K$, and $L$, respectively, leading to the parametrization of the so-called JK-functionals,
\begin{eqnarray}
    E[\{n_i,\phi_i\}] &=& 2\sum_pn_ph_{pp}+\sum_{pq}\tilde{f}_J(n_p, n_q)J_{qp}\\ \nonumber
     &+& \sum_{pq}\tilde{f}_K(n_p, n_q)K_{qp}-\sum_{pq}\tilde{f}_L(n_p, n_q)L_{qp}
    \label{eq:three_blocks}  
\end{eqnarray}
where $h_{pp}$ and the $J$, $K$ and $L$ integrals are computed in the NO basis, 
\begin{equation}
  J_{pq} = \langle pq|pq\rangle, \quad
  K_{pq} = \langle pq|qp\rangle, \quad
  L_{pq} = \langle pp|qq\rangle,
  \label{eq:jkl_integrals}
\end{equation}
with $\langle ij|kl\rangle$ given by Eq.~\eqref{eq:eri}, and $\tilde{f}_J$, $\tilde{f}_K$ and $\tilde{f}_L$ are functions of the ONs that a given NOF prescribes for each channel. This work's aim is the search for the correlation part of these functions, as described in more detail in Section~\ref{sec:fl}. 
One drawback of PNOFs is their strong dependence on the pairing strategy, an active research area \cite{FelipePairingScheme}. Although PNOF5 is an $N$-representable functional, related to an antisymmetrized product of strongly orthogonal geminals \cite{PNOF5equivAPSG}, it fails to capture the dynamic correlation fully \cite{RDMFTBookPernal2016}. Moreover, it has been shown that the leading non-geminal dynamical correlation contributions give rise to non-JKL (non-Coulomb/Exchange-like) multipole-multipole dispersive attractive terms between geminals, with their dependence on ONs still not elucidated \cite{non-JKL}. 
NO-based representations of the 2-RDM have been previously employed to approximate density matrix functionals within the JK-only approximation \cite{JKonly,JKPernal}, recovering a small fraction of the correlation energy \cite{RDMFTBookPernal2016}.

\subsection{Functional Learning}\label{sec:fl}
In this work, we aim not to learn $\Gamma$ itself but its spin-summed cumulant, obtained by removing the mean-field part, 
\begin{equation}
  D^{(0)}_{pq,rs} = \tfrac{1}{2}\,\gamma_{pq}\gamma_{rs}
                  - \tfrac{1}{4}\,\gamma_{ps}\gamma_{rq}
  \label{eq:meanfield}
\end{equation}
from the pair-normalized matrix $D = \Gamma / 2$, 
\begin{equation}
  \Delta_{pq,rs} = D_{pq,rs} - D^{(0)}_{pq,rs} ,
  \label{eq:cumulant}
\end{equation}
where $\Delta$ vanishes for a closed-shell single determinant, so that the learned function carries correlation contribution alone. In the NO basis, $\gamma$ is diagonal, and Eq.~\eqref{eq:meanfield} is determined by the ONs; it is evaluated at the correlated ONs, so Eq.~\eqref{eq:cumulant} is exact for the given reference and introduces no additional approximation.

Of the $N_\mathrm{orb}^4$ elements of $\Delta$, we retain the three families that carry the Coulomb, exchange and time-inversion channels of the NOF energy in Eq.~\eqref{eq:three_blocks},
\begin{equation}
  \Delta^{J}_{pq} = \Delta_{pp,qq}, \ \ 
  \Delta^{K}_{pq} = \Delta_{pq,qp}, \ \ 
  \Delta^{L}_{pq} = \Delta_{pq,pq}, 
  \label{eq:jkl}
\end{equation}
together with the diagonal $p=q$, which is imposed analytically rather than learned, as $\Gamma_{pp,pp} = \Gamma^{(0)}_{pp,pp} + 2n_p(1-n_p)$ with $n_p$ the ON per spin. 
The elements outside Eq.~\eqref{eq:jkl} and the diagonal are kept at their mean-field values, i.e., at zero cumulant. 
Meaning, the functions to learn are,
\begin{equation}
\small
  \Delta^{J}_{pq} = f_J(n_p, n_q), \, 
  \Delta^{K}_{pq} = f_K(n_p, n_q), \, 
  \Delta^{L}_{pq} = f_L(n_p, n_q),
  \label{eq:three-functions}
\end{equation}
where the dependence on the molecular geometry enters through the ONs. 
This restriction to three channels is also adopted by JK- and JKL-type NOFs~\cite{PirisGlobalMethod,JKPernal}. It is exact for a two-electron singlet, whose cumulant has support only on the channels in Eq.~\eqref{eq:jkl} and the diagonal, but becomes an approximation for larger systems.
The occupations fix the magnitudes of the NO amplitudes but not their relative phases. The $J$ and $K$ channels are quadratic in those amplitudes and therefore depend on the occupations alone, whereas $L$ is linear in them and carries a phase that no function of $n_p$ and $n_q$ can reproduce~\cite{JKPernal}. We therefore fit the magnitude of $L$ and recover its phase from the reference 2-RDM at each geometry; more information can be found in Section~\ref{sec:SI}.

The functions $ f_J$, $ f_K$, and $ f_L$ are jointly learned from a given reference data set, for example, FCI or another wavefunction method. Each row corresponds to the canonical orbital pair $p<q$ at one geometry and to one of the three families, carrying the occupations $(n_p,n_q)$ as features and the corresponding element $\Delta^{J}_{pq}$, $\Delta^{K}_{pq}$ or $\Delta^{L}_{pq}$ of Eq.~\eqref{eq:jkl} as target.

The three functions are not applied to every orbital pair. Both searches use the same pair-subspace partition, built once from the reference data and held fixed throughout the search. Following the geminal structure of PNOF5, the orbitals are partitioned using the orbital mutual information  
\begin{equation}
  I_{pq} = S^{(1)}_p + S^{(1)}_q - S^{(2)}_{pq},
  \label{eq:mutualinfo}
\end{equation}
where $S^{(1)}$ and $S^{(2)}$ are the one- and two-orbital entropies, computed for each geometry from the correlated wavefunction and averaged over the scan. Orbitals with a mean occupation above half electron are taken as subspace heads, and each remaining orbital is assigned to the head with which it shares the largest $I_{pq}$, so that no orbital is left out. Pairs within a subspace are learned, while pairs spanning two subspaces are held at $f_J = f_K = f_L = 0$, which corresponds to the independent-pair ansatz of PNOF5. The occupation sum of a subspace is not constrained during the search.

The three families differ in scale by orders of magnitude, so our loss function uses a weighted $L_1$ distance in which each is divided by its own mean absolute target,
\begin{equation}
  \mathcal{L}_{1} = \frac{1}{\sum_{\ell} d_\ell^{-1} N_\ell}
  \sum_{g\in\mathcal G}\sum_{\ell}\sum_{a\in\mathcal I_\ell^{(g)}}
  \frac{\left|f_\ell(\boldsymbol n_a^{(g)})-y_{\ell a}^{(g)}\right|}{d_\ell}
\label{eq:lossdata}
\end{equation}
where $\ell$ runs over the three families of Eq.~\eqref{eq:jkl}, $\mathcal G$
is the set of training geometries, and $\mathcal I_\ell^{(g)}$ contains the
fitted orbital pairs of family $\ell$ at geometry $g$. Each $a=(p,q)$ carries
the occupations $\boldsymbol n_a^{(g)}=(n_p^{(g)},n_q^{(g)})$ and the
corresponding element $y_{\ell a}^{(g)}$ of Eq.~\eqref{eq:jkl} as target, and
$N_\ell=\sum_{g\in\mathcal G}|\mathcal I_\ell^{(g)}|$. The scale of each family
is its mean absolute target floored at a fraction $\epsilon = 10^{-2}$ of the
largest of the three,
\begin{equation}
    d_\ell = \max\big(\overline{\lvert \Delta^{\ell}\rvert},\, \epsilon\, m \big),
\quad m = \max_{\ell'}\ \overline{\lvert \Delta^{\ell'}\rvert}. 
\label{eq:lossscale}
\end{equation}

Each family then contributes its relative error, and the floor prevents a numerically vanishing family from having its noise amplified. The trace and positivity conditions introduced in Section~\ref{sec:rdmft} can be added to the loss as
\begin{equation}
  \mathcal{L}_{\Delta} = \mathcal{L}_{1}
    + \alpha \big[\operatorname{Tr}(\Gamma) - N(N-1)\big]^2
    + \beta\, \mathrm{ReLU}(-\lambda_{min,\Gamma}),
  \label{eq:loss}
\end{equation}

where $\lambda_{min,\Gamma}$ is the minimum eigenvalue of the $\Gamma$ matrix reconstructed from the learned functions. 
The two proposed interpretable AI searching frameworks differ in how these conditions are applied. 
In SyNOF, we test both approaches: first, we set $\alpha = \beta = 0$ and verify the conditions on the reconstructed 2-RDM after the fit; second, we impose the conditions directly as $\alpha = \beta = 1$, which required additional efforts to address compatibility with the underlying SR engine. In CORDEL, they enter the score directly, so the search penalizes candidates that leave the physically allowed region without additional engineering efforts, one of the main advantages of this LLM-based framework: the ease of adding physical constraints.



\begin{figure*}
    \centering
    \includegraphics[width=1.0\linewidth]{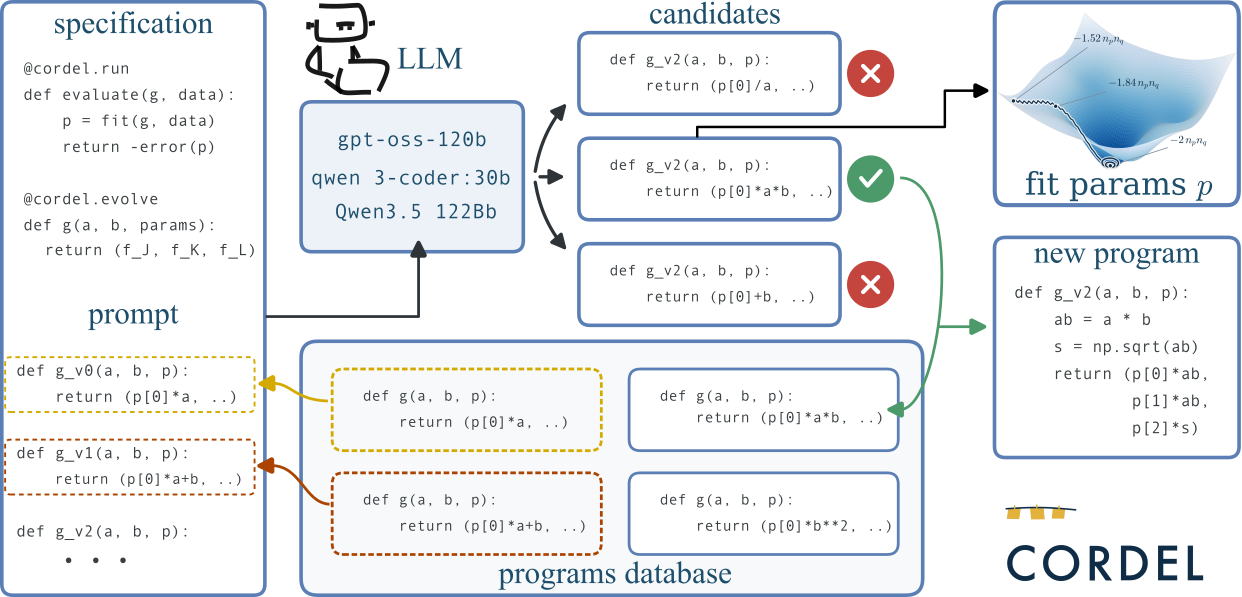}
    \caption{
    CORDEL workflow. The specification (left) defines the evaluation procedure and the function to be evolved. Candidate programs are generated from prompts assembled using previously scored programs stored in the database. Invalid candidates are discarded (red), while valid candidates (green) have their free parameters fitted, are scored, and returned to the database for subsequent iterations. The program structure and its free parameters are searched separately.
    }
    \label{fig:llm_search}
\end{figure*}

\subsection{CORDEL: Agentic functional learning}\label{sec:ai_method}
The search for $f_J$, $f_K$, and $f_L$ can be formulated not in the space of analytical expressions, but instead in the space of executable programs. For example, \textit{evolution through large models}~\cite{lehman2023evolution} and FunSearch \cite{romera2024mathematical} were among the first frameworks to guide the generation and refinement of such programs using LLMs within an evolutionary search scheme. A key advantage of this approach is its straightforward integration with external simulators, which can be used to evaluate and score candidate programs. Building on this paradigm, we developed CORDEL~\footnote{The name also refers to \emph{literatura de cordel}, the Brazilian chapbooks hung on strings in street markets.}, an LLM-guided evolutionary search algorithm for program search that additionally supports continuous parameter optimization; see Fig.~\ref{fig:llm_search}.
Each program therefore defines a family of functionals, whose form is searched by the model and whose constants are searched numerically. Because the evaluator is ordinary code, a physical condition is added by writing it into the score, at negligible cost relative to the parameter fit, and the target of a search is set entirely by the evaluator and by the function to be evolved. Every candidate is returned to the agent together with its own evaluation, giving the error on each channel, the constraint violations it incurred, and the fitted value of every parameter, including those the program turns out not to use. A candidate is also penalized for leaving the physically allowed region, so that accuracy cannot be gained by violating the conditions the reconstruction must satisfy. CORDEL is available at \nolinkurl{github.com/AlexandreDeCamargo/cordel} and runs with open-weight models served locally or through Application Programming Interfaces (APIs).

A search is defined by two pieces of code. The first is the evaluator, which receives a candidate, fits its free constants against reference data, and returns a score. The second is the function to be evolved, given only as a header with a trivial body. For the functionals of Eq.~\eqref{eq:three-functions} that function maps the two occupations of an orbital pair to the three channels, the search starts from,
\begin{lstlisting}[language=Python, style=mystyle, label=lst:dummy_function]
def g(a, b, params):
    return (params[0] * a, # f_J
            params[1] * b,  # f_K
            params[2] * (a + b)) # f_L
\end{lstlisting}
where \texttt{a} and \texttt{b} are the per-spin occupations of the pair, ordered so that \texttt{a} is the larger. No reference functional appears in the specification, and the model is not told that the three outputs are blocks of a 2-RDM. For comparison, a Hartree-Fock-level functional can be written under this framework as,
\begin{lstlisting}[language=Python, style=mystyle, label=lst:pnof5_function]
def g_hf(a, b, params):
    params[0] = -2
    return (params[0]*a*b, a*b, 0) # (f_J, f_K, f_L)
\end{lstlisting} 

A candidate writes the shape of the mapping and may place up to five free constants in it, but does not assign their values. Those are fitted at every evaluation by Powell's method from sixteen random starting points. Candidates are executed in a separate process, and are discarded without a score if they fail to parse, return an object of the wrong shape, produce non-finite values, call the version they were derived from, or exceed their time budget. 

The score is more than a fit residual. A candidate is scored on the targets of Eq.~\eqref{eq:jkl} together with the conditions presented in Section~\ref{sec:rdmft}, through
\begin{equation}
\begin{aligned}
\mathcal L_{\mathrm{joint}}={}&\mathcal{L}_{1}
  +\frac{\eta}{N_{\mathrm{pair}}}\sum_{g\in\mathcal G}\sum_{a\in\mathcal I^{(g)}}
   \left[\big(v_{1a}^{(g)}\big)^2+\big(v_{2a}^{(g)}\big)^2\right]\\
&+\frac{\alpha}{G}\sum_{g\in\mathcal G}
   \left[\operatorname{Tr}(\Gamma^{(g)})-N(N-1)\right]^2\\
&+\frac{\beta}{G}\sum_{g\in\mathcal G}
   \operatorname{ReLU}\!\left(-\lambda_{\min,\Gamma}^{(g)}\right),
\end{aligned}
\label{eq:cordel_loss}
\end{equation}
where $\mathcal G$ is the set of training geometries, $G=|\mathcal G|$ and $\mathcal I^{(g)}$ contains the fitted orbital indices. The score returned to the model is $-\mathcal L_{\mathrm{joint}}$ and
\begin{equation}
\begin{aligned}
  v_1 &= \operatorname{ReLU}\big(\lvert\Gamma_{pq,qp}\rvert-\Gamma_{pp,qq}\big),\\
  v_2 &= \operatorname{ReLU}\big(\lvert f_L\rvert-\sqrt{n_p n_q}\big)
\end{aligned}
\label{eq:bound}
\end{equation}
are the two $2\times2$ conditions evaluated on the pair $a=(p,q)$ at geometry $g$, and $N_{\mathrm{pair}}=\sum_{g\in\mathcal G}\lvert\mathcal I^{(g)}\rvert$.
The first two terms of Eq.~\eqref{eq:cordel_loss} are defined per orbital pair and the last two per geometry. 

Both residuals are principal blocks of $D$. For $v_2$, take the block on the pair configurations $p^2$ and $q^2$, whose off-diagonal entry is the pair-transfer element $D_{(pp),(qq)} = \tfrac{1}{2}\Gamma_{pq,pq} = f_L$, 
\begin{equation}
  \begin{pmatrix} n_p & f_L \\ f_L & n_q \end{pmatrix} \succeq 0 ,
  \label{eq:lblock}
\end{equation}
so that a nonnegative determinant gives $\lvert f_L \rvert \le \sqrt{n_p n_q}$. The diagonal of Eq.~\eqref{eq:lblock} is the prescription of Section~\ref{sec:fl}: $\Gamma_{pp,pp} = \Gamma^{(0)}_{pp,pp} + 2n_p(1-n_p) = 2n_p$ gives $D_{(pp),(pp)} = n_p$. In a general correlated state $D_{(pp),(pp)}$ is the probability that $p$ is doubly occupied, which need not equal the per-spin occupation; the two coincide for a seniority-zero reference, and Eq.~\eqref{eq:lblock} bounds $f_L$ under that prescription.

The conditions entering Eq.~\eqref{eq:cordel_loss} are the trace
$\operatorname{Tr}\Gamma = N(N-1)$ and the positivity of the spin-summed $D$ of Eq.~\eqref{eq:conditions}, the latter through both the block inequalities of Eq.~\eqref{eq:bound} and $\lambda_{\min,\Gamma}$. Under the ansatz of
Section~\ref{sec:fl}, $D$ is block diagonal, with one $N_{\mathrm{orb}} \times N_{\mathrm{orb}}$ block on the configurations $p^2$ and a $2\times2$ block on each $\{pq,qp\}$, so those blocks carry its entire spectrum. The spin-resolved $^2D \succeq 0$, the $Q$ and $G$ conditions, and the higher-order $(2,3)$ and $(2,4)$ conditions are not imposed. The terms of Eq.~\eqref{eq:cordel_loss} penalize violations rather than forbid them, and a finite $\eta$, $\alpha$, or $\beta$ trades a violation against the fitting error, so a candidate that scores well is not thereby established to be $N$-representable. The agent is asked to diagnose the annotated attempts in prose before writing a new version, so that it can act on a constant fitted to zero, or on one channel fitted worse than the other two, rather than on a single number.

For the following, a program represents a candidate function, an island a subpopulation of programs evolving independently, and a cluster a group of programs within an island sharing the same score. Each island is evolved by sampling, and the search loop is sketched in Fig.~\ref{fig:llm_search}. A small number of programs are drawn from an island, each by first choosing a cluster with probability proportional to $e^{\mathcal L_{i}/T}$, where $\mathcal L_{i}$ is the score of Eq.~\eqref{eq:cordel_loss} attached to that cluster, and then a program within that cluster with probability proportional to $e^{-r_i}$, where $r_i$ is its code length rescaled to $[0,1]$ across the island; high-scoring clusters and short programs are thus favored without either choice becoming deterministic. The temperature $T$ falls from its initial value towards zero as programs accumulate on an island and is reset after a fixed number of them, so that each island alternates between sampling its clusters evenly and concentrating on its best one. The programs drawn are then assembled into a prompt in ascending order of score. The LLM emits one new version, which is executed on the training data and scored. It is then registered on the island it came from, where it forms a new cluster or joins an existing one. Periodically, the weaker islands are discarded and re-founded from the best program of a surviving one, which plays the role that migration plays in a multi-population genetic algorithm. 

\subsection{SyNOF: Symbolic Regression}\label{sec:synof}
\begin{figure}[!h]
    \centering
    \includegraphics[width=0.9\linewidth]{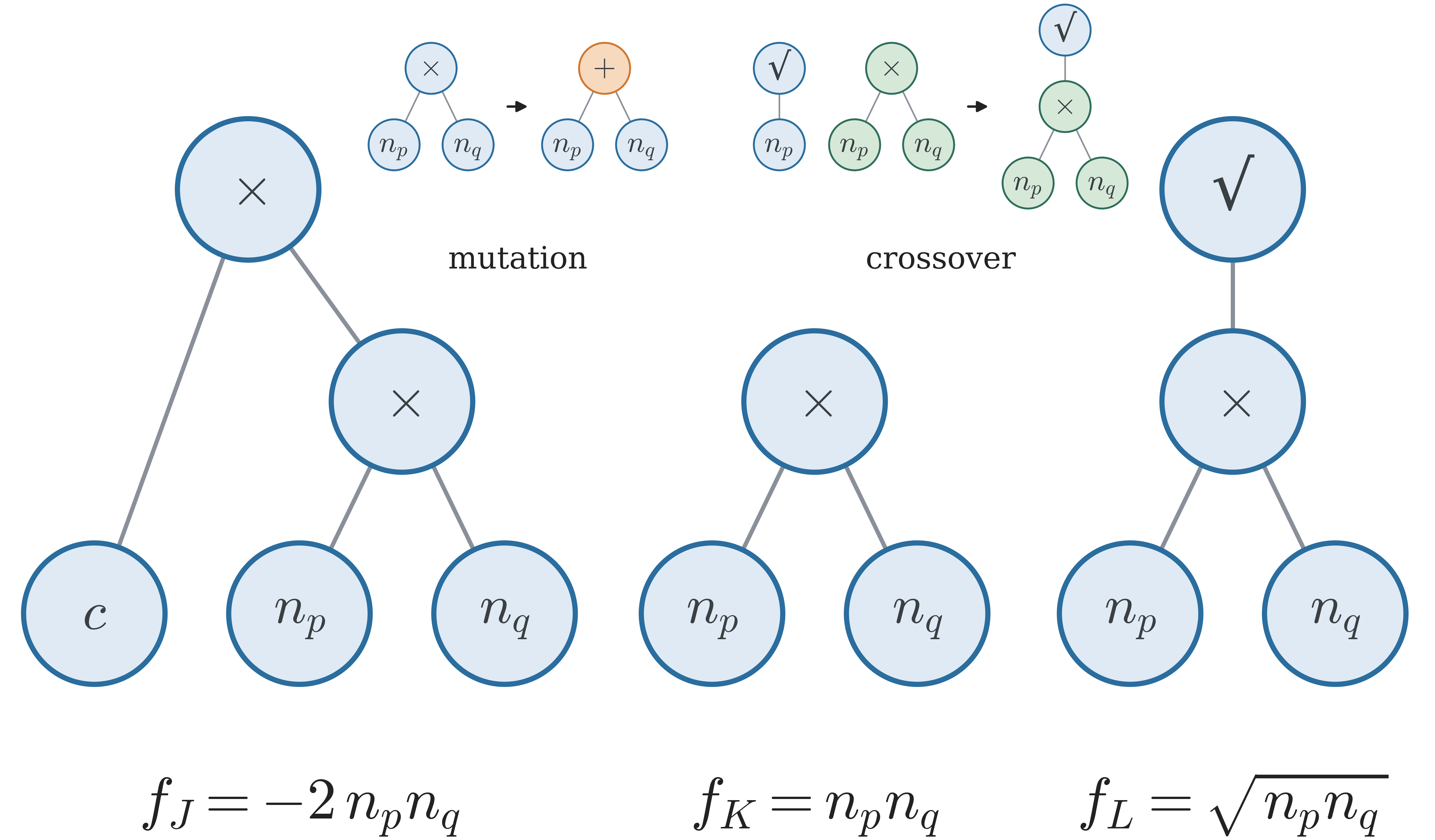}
    \caption{Tree-based representations of the mathematical expressions in SyNOF and PySR for $f_J$, $f_K$, and $f_L$ as a function of the ONs. The insets are the mutation and crossover operations applied to an expression tree.}
    \label{fig:PySR}
\end{figure}

SyNOF provides a second, independent realization of the RDMFT functional-discovery problem based on symbolic regression. In this formulation, the model space is defined by analytical expressions, with candidate expressions generated and evolved through an evolutionary search procedure. SR can be formulated as a multi-objective optimization problem that balances predictive accuracy against expression complexity~\cite{PySR}.
Several approaches to SR have been developed, including Markov-chain Monte Carlo sampling~\cite{guimera2020bayesian}, Pareto-based evolutionary methods~\cite{schmidt2009distilling}, and GFlowNets~\cite{li2023gfn}. SyNOF employs PySR~\cite{PySR} as its SR backend. PySR uses a multi-population evolutionary algorithm in which several populations evolve asynchronously and exchange candidate expressions during the search. See Fig. \ref{fig:PySR} for the tree-based representation of the algorithm. Here, an \textit{individual} denotes a symbolic expression, a \textit{population} denotes a collection of individuals, and \textit{mutations} refer to modifications applied to symbolic expressions during evolution. SyNOF is publicly available at \nolinkurl{github.com/ishume94/SyNOF}.

\begin{figure}[h!]
    \centering
    \includegraphics[width=0.9\linewidth]{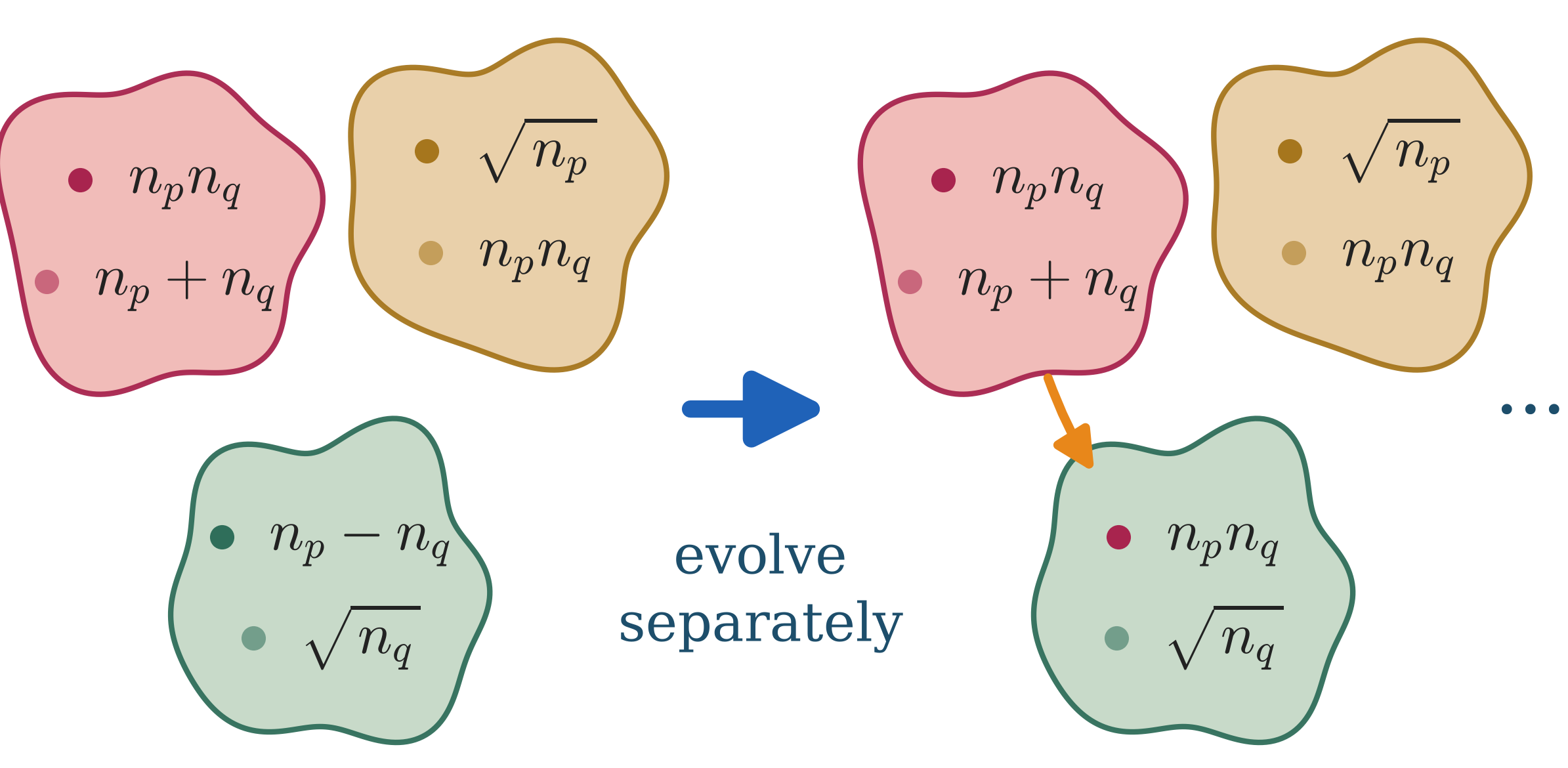}
    \caption{Independent islands evolution in SyNOF.}
    \label{fig:sr_islands}
\end{figure}

Each population uses an evolutionary algorithm with tournament selection for individual selection, plus multiple mutations and crossovers to generate new individuals. For each subset of individuals, the fitness of each is evaluated using a custom loss function, and the winner is selected with probability $p_t$. The probabilities behave as $p_t$, $p_t(1-p_t)$, $p_t(1-p_t)^2, \dots$ for the first, second, third, and so on fittest individuals. The winner is then mutated, or recombined with a second winner, and the offspring replaces the oldest member of the population rather than the least fit. The overall genetic algorithm is embedded in an \textit{evolve-simplify-optimize loop} that creates individual islands of expressions, each undergoing evolution and migrating expressions between islands; see Fig.~\ref{fig:sr_islands}. Further details can be found in Ref. \cite{PySR}. We use SR as an independent check on the agentic search. The two protocols share no code path, no operator set, and no proposal mechanism, so a functional recovered by both is a statement about the reference data and not about a particular search algorithm. 

In SyNOF, we considered two approaches for learning the $f_J$, $f_K$, and $f_L$ functions: i) independent fittings of the different cumulants, employing the $L_1$-loss from~Eq.\eqref{eq:lossdata}. ii) joint learning of the blocks employing a mean-squared-error loss, which allows the implementation of physical constraints as penalties. A variant that regresses each symmetry-unique element $\Gamma_{pq,rs}$
separately is described in Sec.~\ref{sec:si-elementwise}. 
For $N_\ell$ training rows belonging to block $\ell$, and $y_{\ell t}$ targets, the objective for the joint approach in SyNOF is
\begin{equation}
\begin{aligned}
\mathcal L_{\mathrm{joint}}={}&\frac{1}{N_{\mathrm{row}}}\sum_{g\in\mathcal G}\sum_{\ell}\sum_{a\in\mathcal I_\ell^{(g)}}\left[f_\ell(\boldsymbol n_a^{(g)})-y_{\ell a}^{(g)}\right]^2\\
&+\frac{\alpha}{G}\sum_{g\in\mathcal G}\left[\operatorname{Tr}(\Gamma_{\mathrm{SyNOF}}^{(g)})-N_g(N_g-1)\right]^2\\
&+\frac{\beta}{G}\sum_{g\in\mathcal G}\operatorname{ReLU}\!\left(-\lambda^{(g)}_{\min,\Gamma_{SyNOF}}\right),
\end{aligned}
\label{eq:synof_code_penalty_loss}
\end{equation}
where $\mathcal I_\ell^{(g)}$ contains the fitted orbital indices for block $\ell$ at geometry $g$. Each tuple $a$ identifies the occupation inputs $\boldsymbol n_a^{(g)}$ and the corresponding reference target $y_{\ell a}^{(g)}$; for a $JKL$ channel, $a=(p,q)$ and $\boldsymbol n_a^{(g)}=(n_p^{(g)},n_q^{(g)})$. This allows for future extensions towards non-JKL functional discovery. The number of training rows in block $\ell$ is $N_\ell=\sum_{g\in\mathcal G}|\mathcal I_\ell^{(g)}|$, and $N_{\mathrm{row}}=\sum_\ell N_\ell$. The electron number is obtained from the per-spin occupations as $N_g=2\sum_p n_p^{(g)}=N$ for all geometries of the same molecule. Thus, similarly to CORDEL, the fitting term averages over scalar training targets, while the trace and positivity penalties average over complete geometries.

\section{Computational details}\label{sec:ComputationalDetails}
In this section, we detail the workflow used to (i) generate FCI training data (including 1- and 2-RDMs in a tracked NO basis) and the settings with which the spin-summed spatial $\Gamma$ elements are fitted as functions of the NO occupations by (ii) CORDEL and (iii) SyNOF. 

\subsection{Reference data}\label{sec:fci_data}

All geometries were generated by scanning a single scalar parameter $R$ over a uniform grid, $R \in [R_{\min},R_{\max}]$, with $N_{\text{pts}}$ points. We use $R_{\min}=0.5$~\AA, $R_{\max}=5.0$~\AA, with 100 points. For \ce{H2}, \ce{LiH}, \ce{N2} and \ce{Li2}, $R$ is the bond length; for \ce{(H2)2} it is the bond length of both fragments, which are held $8$~\AA\ apart and stretched together. The reference is FCI in the cc-pVDZ basis set for \ce{H2}, \ce{(H2)2}, and \ce{LiH}, and orbital-optimized doubly occupied configuration interaction (DOCI) in the STO-6G basis set for \ce{N2} and \ce{Li2}.

For each $R$ value the correlated calculation is performed, the 1-RDM and 2-RDM
are constructed, followed by a transformation to a NO basis,
and both are saved alongside the ONs and the transformation
matrices. The SCF convergence is set to $10^{-10}$ and the solver to $10^{-12}$.

A key consideration for our implementation is to maintain consistent orbital labeling throughout the $R$ scan, so that the occupations $n_p(R)$ and the targets $J_{pq}(R)$, $K_{pq}(R)$ and $L_{pq}(R)$ refer to the same orbitals at every geometry.

NOs obtained by diagonalizing the correlated 1-RDM can swap order or change phase discontinuously as $R$ varies, especially near avoided crossings or when occupations are near-degenerate. To enforce a consistent NO labeling, the code applies an explicit tracking step: First, compute ``raw'' NOs at geometry $k$ by diagonalizing the 1-RDM, $\gamma = \mathbf{U}_{\mathrm{diag}} \,\mathrm{diag}(\mathbf{n}_{\mathrm{diag}})\, \mathbf{U}_{\mathrm{diag}}^\dagger$, and express them in the AO basis, $\mathbf{C}_{\mathrm{NO,diag}}=\mathbf{C}_{\mathrm{MO}}\,\mathbf{U}_{\mathrm{diag}}$. Build the AO overlap between consecutive geometries, $\mathbf{S}_{\mathrm{AO}}=\langle \chi^{(k-1)}|\chi^{(k)}\rangle$, and form the NO-to-NO overlap matrix
\begin{equation}
  \mathbf{S}_{\mathrm{NO}} = \left(\mathbf{C}_{\mathrm{NO,tr}}^{(k-1)}\right)^\dagger
  \mathbf{S}_{\mathrm{AO}}
  \mathbf{C}_{\mathrm{NO,diag}}^{(k)}.
\end{equation}
Next, our implementation finds a one-to-one permutation that maximizes the overlaps and applies it to reorder the current NOs to align with the previously tracked NOs. Finally, we fix the arbitrary orbital phases by enforcing positive diagonal overlaps, i.e., multiply each tracked orbital by $\pm 1$ so that $\mathrm{Re}[\mathbf{S}_{\mathrm{NO}}]_{ii}>0$ after mapping.

This procedure ensures that the occupations refer to the same orbital index ordering across all $R$, and that the tensor elements $\Gamma_{pq,rs}(R)$ are expressed in a basis whose indices $(p,q,r,s)$ correspond to a continuously tracked set of NOs. Consequently, each learned function is trained on a consistent semantics across the data set, reducing spurious noise from orbital relabeling. Orbitals whose occupations coincide within a relative tolerance of $10^{-5}$ are defined only up to rotation among themselves, which leaves $\gamma$ unchanged but not $\Gamma$; such blocks are fixed to a localized basis before the 2-RDM is saved. At multiple stages, the code verifies the conditions of Eq.~\eqref{eq:conditions} with a maximum absolute deviation of $10^{-8}$ as a numerical diagnostic; the only exception is the no-pairing campaign of
Sec.~\ref{sec:results}, where the violations are reported against a looser
threshold that is stated there.

Both searches load, for each geometry, the tracked spin-summed ONs and the tracked NO-basis 2-RDM, from which the rows described in Section~\ref{sec:fl} are built. The partition of Eq.~\eqref{eq:mutualinfo} is determined once per system. It returns one subspace per electron pair and leaves no orbital unassigned, without being constrained to do either: the subspace occupation sums come out of the reference data as one electron pair to within $6\times10^{-3}$. How much it restricts the fit varies with the system. \ce{H2} and \ce{(H2)2} fall into subspaces of ten orbitals, so every pair, or every pair within a fragment, is fitted; \ce{LiH} and \ce{Li2} split into two and three subspaces; and the \ce{N2} partition is seven subspaces of at most two orbitals, where three of the forty-five pairs are fitted.

\subsection{CORDEL}
$f_J$, $f_K$, and $f_L$ candidates are generated with open-weight LLMs served locally through Ollama and vLLM. The results reported in this work used Qwen3-Coder-30B; we also tested Qwen3-Coder-14B, Qwen2.5-14B, GPT-OSS-120B, and Qwen3.5 122B-A10B Instruct. We also ran two campaigns against commercial models, Claude Sonnet 5 and Claude Opus 5.5, accessed through the Anthropic API with adaptive extended thinking enabled. Each candidate was executed in a separate process with a wall-clock budget of $600$s.

The first two terms of Eq.~\eqref{eq:cordel_loss} are generally non-convex in the free constants of a candidate, so we fitted them using Powell's method from sixteen starting points. The first point was the fixed vector $(1,0,0,0,0)$. The other fifteen had each component drawn independently from a normal distribution of zero mean and standard deviation $0.5$. The best of the sixteen was minimized again from its own optimum and kept only if the loss decreased. The trace and positivity terms are then evaluated once, on the fitted candidate. We used $\eta = 10$ and $\alpha = \beta = 0.3$ presented in Eq.~\eqref{eq:cordel_loss}.

The initial programs are separated into islands, and each prompt combines two of them drawn from a randomly chosen island. We selected the cluster by a softmax over the scores with an initial temperature of $0.1$ and a reset period of $300$ programs, and within each cluster, we favored shorter code. Every $20$ prompts, we discarded the weaker half of the islands and re-founded them from the best program of a surviving island.

Each search campaign ran until it had scored $1,000$ candidates or until the best score reached $-10^{-5}$; the budget counts candidates rather than prompts, and each prompt was answered with four independent samples. The number of candidates scored in each campaign is reported with the results. The constant fit of a given candidate is deterministic, since the sixteen random restarts are drawn from a fixed seed. Still, the search itself is not: the island, cluster, and program draws are unseeded. The sampling is stochastic, so the reproducible object is the recovered functional rather than the trajectory that reached it.

The prompt states that the three targets vanish as $n_p n_q$ goes to zero and that fractional powers are worth trying. It contains no reference functional and does not identify the outputs as blocks of a 2-RDM. A complete prompt is reproduced in Section~\ref{sec:si-prompt}. After each search, we extracted the highest-scoring program of every island with its fitted constants, the predictions $\hat{\Gamma}(R)$ at each geometry, and the energies reconstructed from them.

The constants a search returns are fitted numbers and rarely land exactly on a simple value. Before the reconstruction, we therefore snap each fitted constant to the nearest rational with denominator at most four, accepting the substitution when it lies within $5\times10^{-3}$ of the fitted value. The snapping tolerance and denominator bound differ from those used in SyNOF, Section~\ref{sec:cd-synof}, because here it is the numerical constants of a program that are snapped rather than those of a symbolic expression. The energies we report use the snapped constants; the scores are those of the raw fit.


\subsection{SyNOF}\label{sec:cd-synof}
SyNOF uses PySR as its symbolic-regression engine. Although PySR is primarily designed for scalar-valued function discovery, multi-output functional discovery can be recast as a scalar regression problem through vectorization and channel encoding. In SyNOF, much of the physical structure is therefore imposed before the symbolic search begins. For each orbital pair, the regression target is a symmetry-unique element of $\Gamma$. The tensor is first verified to satisfy $\Gamma_{pq,rs} = \Gamma_{qp,sr} = \Gamma_{rs,pq}$ to within $10^{-8}$, and each orbit of that symmetry group then contributes a single target. In the $J$ channel, for example, $\Gamma_{pp,qq}$ and $\Gamma_{qq,pp}$ are checked against each other and enter as one. Orbital pairs are further restricted to a physically relevant subspace defined using the orbital mutual information of Eq.~\eqref{eq:mutualinfo}. For the $L$ channel, the phase is removed from the target before fitting and restored during reconstruction, such that the symbolic search acts only on the component determined by the orbital occupations.

The three functions, $f_J$, $f_K$, and $f_L$, are then optimized within a
single symbolic-regression run. Each data row contains the occupations $n_p$
and $n_q$, together with three indicator variables identifying the
corresponding block. The regression model is written as
$\sum_\ell \mathbb{1}_\ell\, f_\ell(n_p,n_q)$, where $\mathbb{1}_\ell$ is the
indicator for block $\ell$, so that each row reduces to the appropriate
function $f_\ell(n_p,n_q)$. Consequently, the three blocks share a single
search procedure, Pareto front, and scalar objective, rather than being fitted
independently.

The main hyperparameters used in SyNOF are summarized below:
\begin{itemize}[leftmargin=*]
\item \textbf{Operators:} binary operators ${+,-,\times,\div}$ and the unary operator \texttt{sqrt}; nested square roots are not permitted.
\item \textbf{Complexity limits:} \texttt{maxsize=30} and \texttt{maxdepth=20}, with each constant and variable reference assigned unit complexity.
\item \textbf{Evolution settings:} \texttt{populations=200}, \texttt{population\_size=30}, and \texttt{niterations=1000}.
\item \textbf{Batching:} \texttt{batch\_size=2000} is used during the search. Candidate expressions on the Pareto front are subsequently evaluated on the full data set, such that the reported losses correspond to full-data evaluations.
\item \textbf{Stopping criteria:} the search terminates when the loss falls below $10^{-5}$ or when a wall-clock limit is reached.
\item \textbf{Numerical settings:} a fixed random seed is used with serial deterministic evolution and double precision throughout; denoising and feature selection are disabled.
\end{itemize}

The expressions returned by PySR generally contain fitted numerical constants, such as $-1.9999416$, which can obscure an otherwise simple analytical form. We therefore post-process the discovered expressions by snapping constants that lie within $10^{-2}$ of zero, an integer, or a rational number with denominator at most $16$. The resulting expressions are then algebraically simplified considering that the ONs are positive, which is required, for example, to move multiplicative factors through square roots. Because this procedure modifies the fitted constants and may eliminate terms, we evaluate and report the $L_1$ error of both the original and the snapped expressions.

After fitting, SyNOF extracts (i) the numerical predictions $\hat{\Gamma}(R)$ for all geometries and (ii) the full Pareto front of candidate expressions. PySR's default selection rule, \texttt{model\_selection="best"}, considers expressions whose loss lies within a factor of $1.5$ of the minimum loss on the Pareto front and selects the model with the largest improvement in loss per unit increase in complexity. Thus, the expression labeled as ``best'' is the most parsimonious among the near-optimal candidates, rather than necessarily the expression with the lowest loss.
Because the reconstructed energy does not vary monotonically with symbolic-regression loss along the Pareto front, we retain and evaluate every Pareto-optimal expression, reporting each together with its reconstructed energy. We additionally tested the penalized loss defined in Eq.~\eqref{eq:loss}. For both DOCI systems, this procedure recovered the same functionals as the unpenalized search; therefore, the results reported below use $\alpha=\beta=0$.

A practical limitation of SyNOF is that substantial problem-specific engineering is required to adapt a general-purpose symbolic-regression engine to the RDMFT setting. PySR exposes a fixed interface of features, targets, and the score function, so every other aspect of the physical model, including channel encoding, symmetry handling, target preprocessing, reconstruction, and constraint evaluation, must be implemented externally around it. Imposing the trace and positivity conditions on the search itself requires the objective to be expressed in the engine's own language and injected into it, and reaching that point took many modifications to the pipeline. This makes SyNOF approach less modular and more difficult to extend when the underlying physical model or constraints change. By contrast, the evaluator of a program search like CORDEL is ordinary code: the same conditions are a few lines of it, an external simulator can be called directly from within the scoring function, and admitting a new input or a new channel is a change to the function header. We therefore view SyNOF primarily as a complementary and independent validation framework, rather than as the most scalable route for future physics-constrained functional discovery.


\section{Results} \label{sec:results}
We test CORDEL and SyNOF on five different molecules: \ce{H2}, \ce{(H2)2}, \ce{LiH}, \ce{Li2} and \ce{N2}. For each
molecule, the expression returned is used to reconstruct the 2-RDM and, with it, evaluate the total energy and compare against the reference data. The conditions of Section~\ref{sec:theoretical_methods} are verified on that reconstruction. Both searches are scored on the targets of Eq.~\eqref{eq:jkl}, but not with the same number: the normalization differs, and the conditions enter the CORDEL score where the SyNOF only verifies them after an unpenalized fit. We therefore compare the two only on the reconstructed energy.

In every case, the 2-RDM is rebuilt from the returned expression alone: the mean field evaluated at the correlated ONs, the analytic diagonal, the learned $J$, $K$ and $L$ blocks with the L\"owdin--Shull sign restored, and the mean-field value elsewhere. No reference 2-RDM element enters the reconstruction. Energies are reported over the full scan of $100$ geometries, $R = 0.5$--$5.0$~\AA{}, as the mean absolute deviation and the maximum deviation from the reference. The reference 2-RDMs recover the FCI energy up to numerical precision. 

\begin{figure*}
    \centering
    \includegraphics[
        width=\textwidth,
        height=0.9\textheight,
        keepaspectratio
    ]{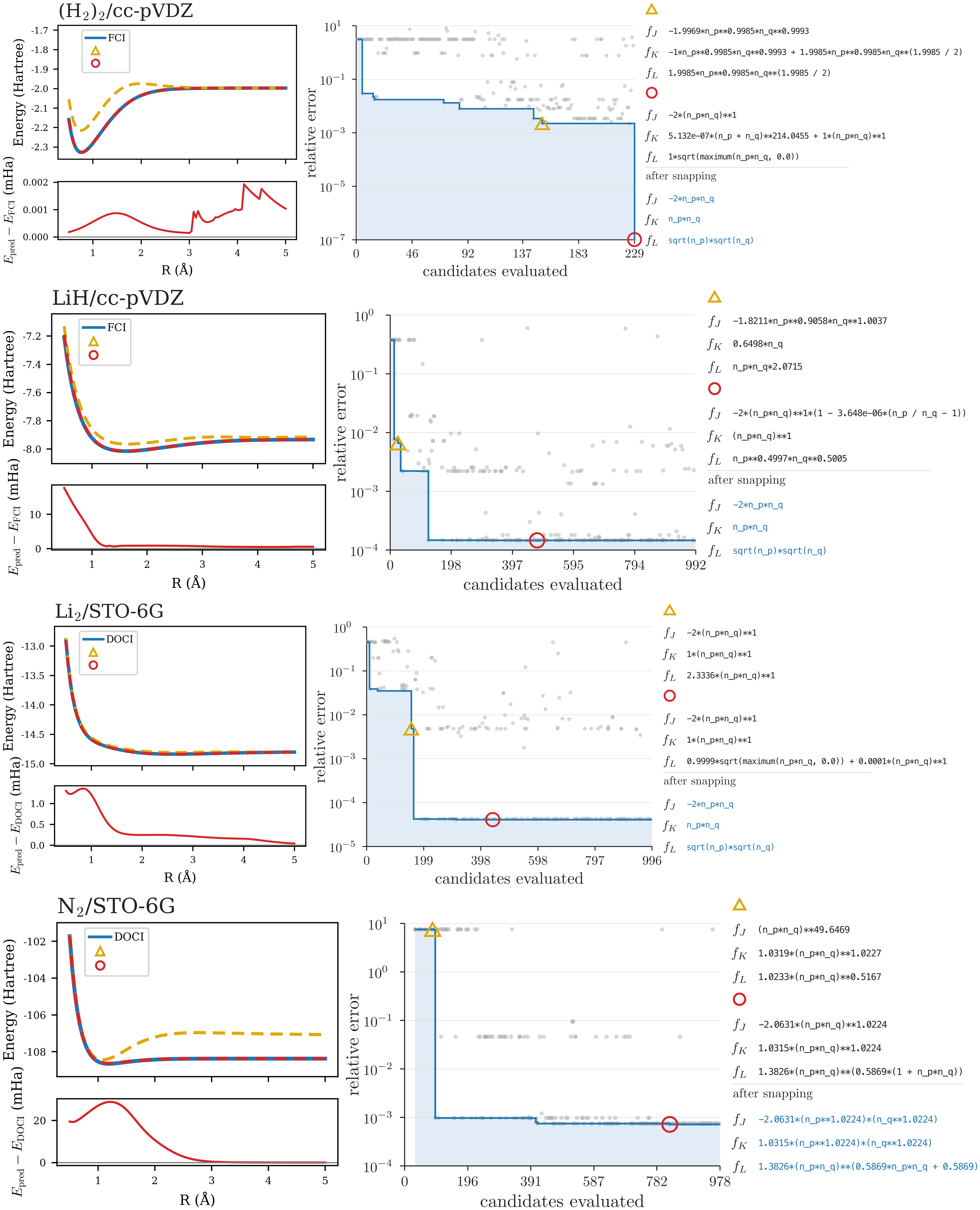}
    \caption{CORDEL search and reconstruction for \ce{(H2)2}/cc-pVDZ, \ce{LiH}/cc-pVDZ, \ce{Li2}/STO-6G and \ce{N2}/STO-6G. The search panels give the loss of the best expression at each complexity (grey) and the best over all complexities (blue), against the number of expression evaluations counted in units of a full pass over the data set.}
    \label{fig:h4_lih_cordel}
\end{figure*}

Each CORDEL campaign search for \ce{H2} and \ce{(H2)2} stops early, after $65$ and $229$ candidates, at losses of $1.7\times10^{-16}$ and $1.0\times10^{-7}$. The remaining campaigns run to the budget: the best candidate appears at $477$ of $992$ for \ce{LiH} ($1.46\times10^{-4}$), at $440$ of $996$ for \ce{Li2} ($4.09\times10^{-5}$) and at $822$ of $978$ for \ce{N2} ($7.17\times10^{-4}$), and no later proposal improves on it. \ce{N2} is the only campaign in which a candidate violating the conditions was rejected at evaluation rather than penalized in the score; the filter discarded $450$ of the $978$ candidates it scored. The loss histories are the search panels displayed in
Fig.~\ref{fig:h4_lih_cordel}.

\begin{figure}
    \centering
    \includegraphics[width=\linewidth]{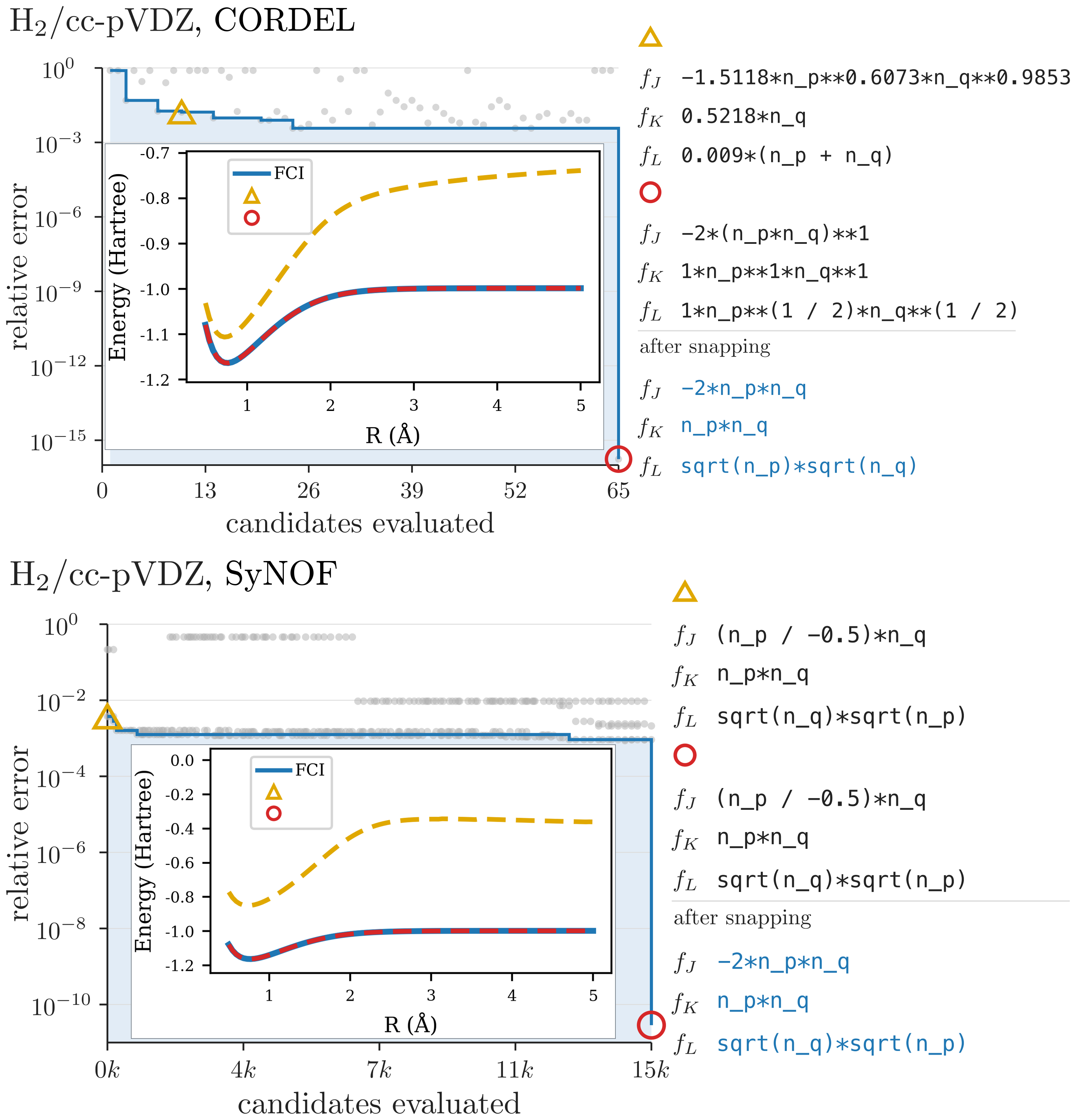}
    \caption{CORDEL and SyNOF search and reconstruction for \ce{H2}}
    \label{fig:h2_cordel_synof}
\end{figure}

For \ce{H2}, \ce{(H2)2}, \ce{LiH} and \ce{Li2} the campaign search returns, 
\begin{equation}
  f_J = -2\,n_p n_q, \qquad
  f_K = n_p n_q, \qquad
  f_L = \sqrt{n_p n_q},
  \label{eq:recovered}
\end{equation}
which was found after snapping the constants and simplifying the expressions; full original expressions are listed in Section~\ref{sec:si-raw} in the SI. For CORDEL campaigns, no reference functional entered the objective, the prompt, or the initialization. 
Eq.~\ref{eq:recovered} is known as the PNOF5 functional \cite{PNOF5equivAPSG}. 
For \ce{H2} this is the exact functional: the cumulant of a two-electron singlet is supported entirely on the channels of Eq.~\eqref{eq:jkl} and the diagonal, so the ansatz is complete. The blocks are reproduced to a relative $9.0\times10^{-15}$ and the energy to $2.5\times10^{-12}$~mHa on average, with a largest deviation of $6.0\times10^{-12}$~mHa, below the internal consistency of the reference 2-RDM itself. The agreement in Fig.~\ref{fig:h2_cordel_synof} for both frameworks is therefore set by numerical precision, and not by the functional. 

For \ce{(H2)2} at $8$~\AA{} apart, each \ce{H2} fragment has the same rational as for an individual \ce{H2}, where PNOF5 is exact. 
The campaign search returns the same expressions (Eq.~\eqref{eq:recovered}), and the error stays below $0.002$~mHa over the whole potential energy curve.
For \ce{LiH}, PNOF5 is a genuine approximation: the error reaches $17.7$~mHa at $0.5$~\AA{} and falls to a plateau near $0.8$~mHa beyond $1.2$~\AA{}; see Fig.~\ref{fig:h4_lih_cordel}.
\ce{LiH} is the first molecule of the set for which the found functional is not accurate to within chemical accuracy. Against the FCI reference data, the error cannot be assigned to a single source: the restriction to the channels of Eq.~\eqref{eq:jkl}, the analytic diagonal, and the neglect of inter-subspace pairs are all active at once. 

Isolating the effect of the subspace restriction requires a reference on which the other two are exact, and the DOCI seniority-zero wavefunction is one. Its cumulant carries no weight outside the channels of Eq.~\eqref{eq:jkl}, and the analytic diagonal reproduces the reference $\Gamma_{pppp}$ to within $2\times10^{-15}$, against $8.6\times10^{-4}$ for \ce{LiH}. The only approximation left in force is then the restriction of the learned blocks to pairs within one subspace, and whatever residual survives measures that restriction and nothing else. For \ce{Li2}, the search returns Eq.~\eqref{eq:recovered} once more, and that residual is $0.37$~mHa on average. SyNOF returns the same expressions, and the two reconstructions are numerically identical, $17.68$~mHa at worst for \ce{LiH} and $1.36$~mHa for \ce{Li2}, so the recovery of PNOF5 is a property of the reference data and not of either search.

\ce{N2} is the only system considered in which the searches are not a reparameterization of PNOF5. 
CORDEL returns, 
\begin{equation}
\begin{aligned}
  f_J &= -2.06306\,(n_p n_q)^{1.0224}, \\
  f_K &= \phantom{-}n_p n_q, \\
  f_L &= \phantom{-}1.3810\,(n_p n_q)^{0.5873\,(1 + n_p n_q)} ,
\end{aligned}
\label{eq:n2cordel}
\end{equation}
and SyNOF returns 
\begin{equation}
\begin{aligned}
  f_J &= -2\,(1-n_p)(1-n_q), \\
  f_K &= \phantom{-}(1-n_p)(1-n_q), \\
  f_L &= \phantom{-}\sqrt{(1-n_p)(1-n_q)}.
\end{aligned}
\label{eq:n2synof}
\end{equation}
Eq.~\eqref{eq:n2synof} is Eq.~\eqref{eq:recovered} written through the pairing constraint, $(1-n_p)(1-n_q)$ in place of $n_p n_q$, the two coinciding only where a subspace holds exactly one electron pair.

\begin{figure}
    \centering
    \includegraphics[width=\linewidth]{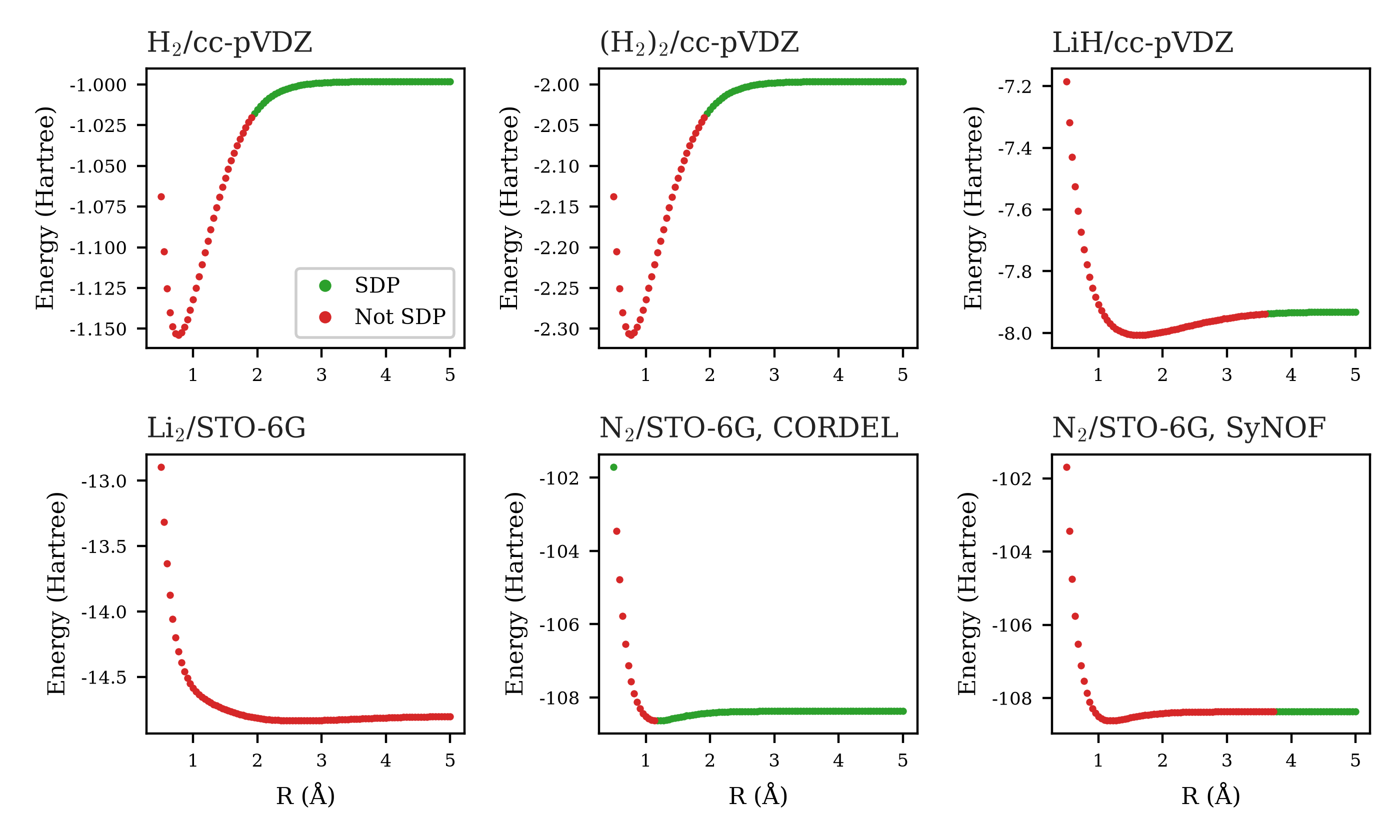}
    \caption{Positivity of $D$ along each scan. The first four panels apply the
\ce{N2} expression of Eq.~\eqref{eq:n2cordel} unchanged to systems that did
not enter its search; the last two give the \ce{N2} reconstructions of
Eq.~\eqref{eq:n2cordel} and Eq.~\eqref{eq:n2synof} on \ce{N2} itself.}
    \label{fig:n2_form_sdp}
\end{figure}

\begin{figure}
    \centering
    \includegraphics[width=\linewidth]{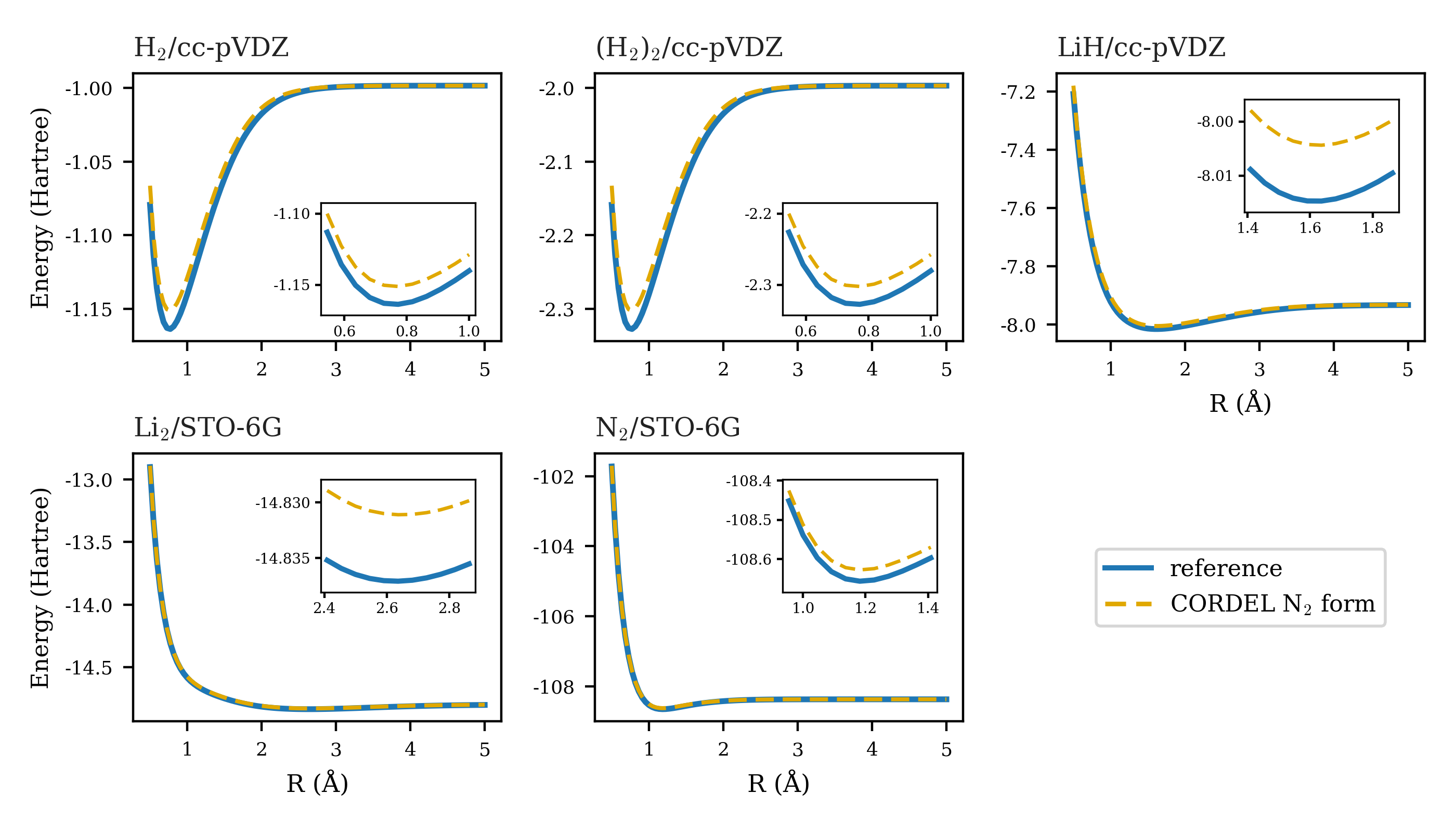}
    \caption{The \ce{N2} expression returned by CORDEL, applied unchanged to all five systems. Insets zoom on the equilibrium region of each curve.}
    \label{fig:transfer}
\end{figure}

The two expressions differ in how far they reach. Applied unchanged to the other four systems, none of which entered its search, the expression of Eq.~\eqref{eq:n2cordel} stays between $3.5$ and $8.0$~mHa in the mean and follows every potential energy curve, Fig.~\ref{fig:transfer}. The deviation is largest at short bond lengths and vanishes towards dissociation, falling below $1.6$~mHa at $5$~\AA{} for all five; near the equilibrium geometry, shown in the insets, it ranges from $6$ to $29$~mHa. That agreement is in the
energy alone. The reconstruction is not $N$-representable away from \ce{N2}, Fig.~\ref{fig:n2_form_sdp}, the smallest eigenvalue of $D$ reaching $-9.9\times10^{-4}$ for \ce{H2} and \ce{(H2)2}, where $54$ of the $100$ geometries violates the $10^{-8}$ tolerance, and $-4.5\times10^{-3}$ and $-8.4\times10^{-3}$ for \ce{LiH} and \ce{Li2}, where every geometry does. The form carries the energetics of systems it was not fitted on without carrying the conditions that make the underlying 2-RDM admissible. 

The expression of Eq.~\eqref{eq:n2synof} is not transferable, and this can be seen without computing an energy. A pair with an empty orbital contributes nothing to the 2-RDM, so all three blocks of Eq.~\eqref{eq:jkl} go to zero with $n_p n_q$, whereas $(1-n_p)(1-n_q)$ does so only when one of the two orbitals is nearly full. That holds in \ce{N2}, where every learned subspace is a two-orbital geminal, and fails for the other molecules reported here. The two forms differ only in the argument carried by the three channels, and $(1-n_p)(1-n_q) - n_p n_q = 1 - (n_p + n_q)$, so they agree where a pair exhausts its subspace, and it holds one electron pair. Assignment by mutual information does not impose the second condition: on \ce{N2} the pair sums depart from one by up to $3.3\times10^{-3}$, and that residual is the whole difference between the two reconstructions. Neither improves on PNOF5 for \ce{N2} itself, which gives $3.80$~mHa in the mean against $8.44$ for Eq.~\eqref{eq:n2cordel} and $9.78$ for Eq.~\eqref{eq:n2synof}, with largest deviations of $13.5$, $28.9$ and $37.2$~mHa.

The outcome does not depend on the model being open-weight. The \ce{N2} search campaign with Claude Sonnet 5 returns Eq.~\eqref{eq:n2synof}, PNOF5 again through the pairing constraint; residual exponents of $0.0141$ survive snapping and leave the reconstruction $0.1$~mHa from it. Although SyNOF is the more expensive approach, we highlight the fact that it recovers the same expression as CORDEL with the Claude Sonnet 5 model. Recent developments on PySR might enable more efficient evaluations and lower engineering efforts required to adapt the conditions necessary in NOFT, being an important perspective to explore in future work. The expressions obtained by the models before snapping are reported in Tables~\ref{tab:si-raw-cordel} and~\ref{tab:si-raw-synof} in Section~\ref{sec:SI}. 

The $D$ condition is checked on every reconstruction by diagonalizing $D_{(pr),(qs)}$ at each geometry. PNOF5 saturates it by construction rather than satisfying it with margin: its smallest eigenvalue stays within $10^{-15}$ of zero at every geometry of every molecule. The reference 2-RDMs behave similarly, with one exception: the DOCI 2-RDM of \ce{N2} is strictly positive at $3.8\times10^{-8}$. A threshold set there would reject PNOF5 itself, so CORDEL's rejection threshold is scaled down from the reference minimum. SyNOF instead verifies the condition after the fit, at a fixed tolerance of $10^{-8}$.
The four molecules that return Eq.~\eqref{eq:recovered} are the PNOF5 case just described; \ce{N2} is the only one whose expressions are new, and Fig.~\ref{fig:n2_form_sdp} shows that both of its reconstructions satisfy $D \succeq 0$ at every geometry.

To test the capacity of the model beyond the pairing scheme, we have run a
campaign placing every orbital in a single subspace so that each orbital pair
enters as a learned row and the model is never told which orbitals share a
geminal; the orbital mutual information is retained only to fix the
L\"owdin--Shull signs. Pairs whose largest cumulant target stays below $0.05$
across the scan are held at zero cumulant, so the learned set is selected by
magnitude rather than by pairing. The aim has been to establish whether, with
that bias removed, the search reaches an expression beyond PNOF5 that remains
$N$-representable. The campaign used Claude Opus 5.5 and the best expression
found is given by
\begin{equation}
\small
\begin{aligned}
  f_J &= -\tfrac{1}{9}\bigl[n_p(1-n_p)+n_q(1-n_q)\bigr], \\
  f_K &= n_p n_q + \Delta_{pq}\tanh\!\Bigl(-0.2883 \\ &\quad
         - 398.6667\,
         \frac{\sqrt{n_p(1-n_p)\,n_q(1-n_q)}}{n_p n_q}\Bigr), \\
   f_L &=  \sqrt{n_p n_q}
\end{aligned}
\label{eq:n2opus354}
\end{equation}
with $\Delta_{pq} = \max\!\bigl(2\,n_p n_q + f_J,\; 0\bigr)$. The trace
condition fixes the $J$ channel completely: with every orbital pair carrying
the same $f_J$, imposing $\text{Tr} = N(N-1)$ leaves a single coefficient,
$1/(N_\mathrm{orb} - 1) = 1/9$ here, and the search has recovered it to eight
digits. The remaining two channels write the conditions of
Eq.~\eqref{eq:bound} into the ansatz itself rather than into the penalties:
since $\Gamma_{pp,qq} = 2\Delta_{pq}$ and
$\Gamma_{pq,qp} = 2\Delta_{pq}\tanh(\cdot)$, the hyperbolic tangent enforces
$\lvert\Gamma_{pq,qp}\rvert\le\Gamma_{pp,qq}$ by construction, and the $L$ channel sits at its bound, $f_L = \sqrt{n_pn_q}$, the same
magnitude as PNOF5.
\begin{figure}
    \centering
    \includegraphics[width=0.7\linewidth]{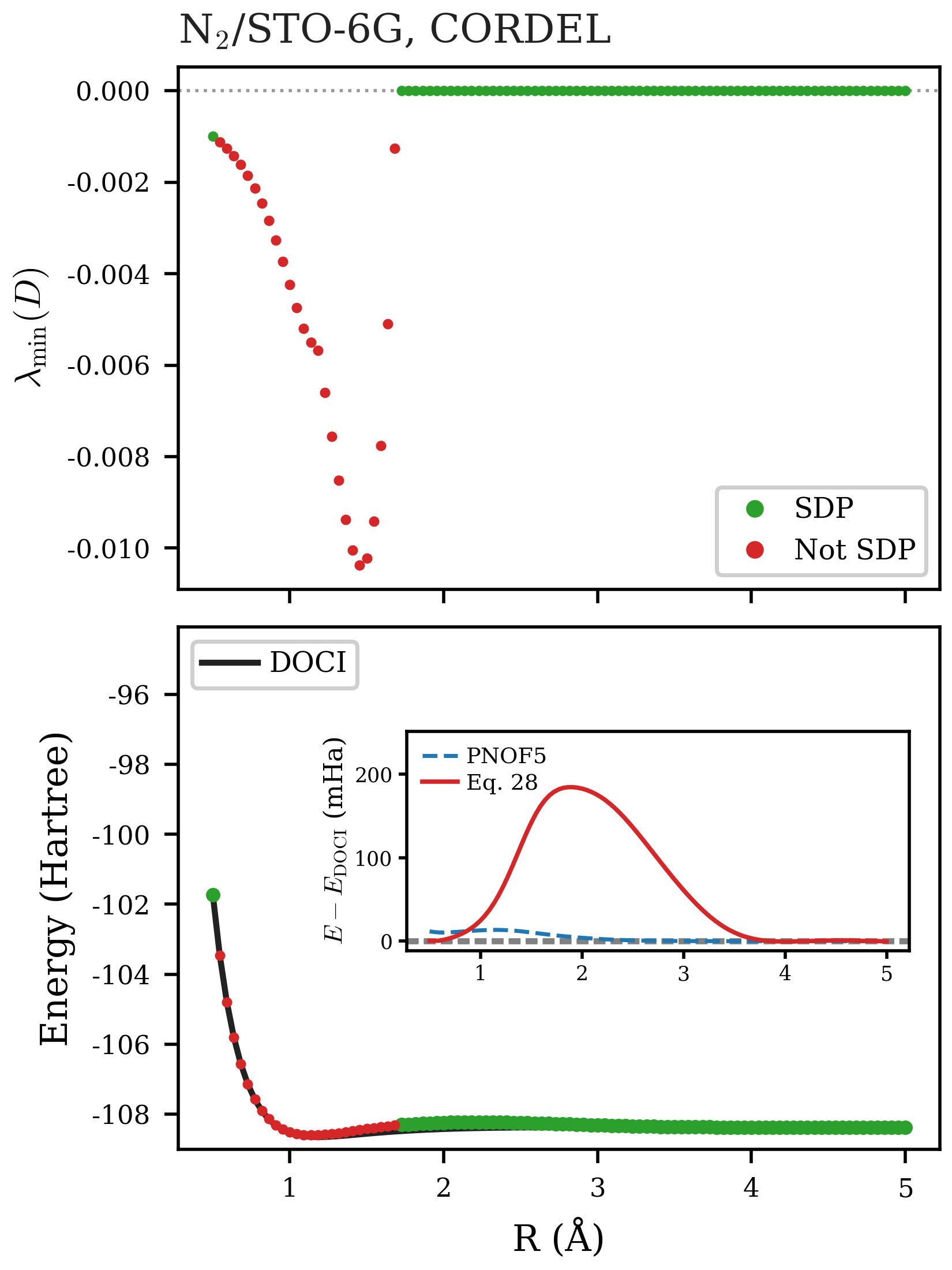}
    \caption{Positivity of $D$ along the scan: the lowest eigenvalue of $D$ and the energy against PNOF5 and the DOCI reference.}
    \label{fig:n2_opus}
\end{figure}

The trace condition is guaranteed through the
whole scan, with the largest error of $5\times10^{-7}$ at $R=4.77$ Å. As Fig.~\ref{fig:n2_opus} shows, the
lowest eigenvalue of $D$ is negative at every geometry, but only marginally so:
it stays at machine precision over most of the scan and dips to $-1.0\times
10^{-2}$ around $R=1.45$ Å, so $74$ of the $100$ geometries fall within the
$10^{-3}$ tolerance and the $26$ points outside it form a single contiguous window at short bond length, $R=0.55$ to $1.68$ Å. The energy shows the cost: the candidate misses the
DOCI curve by $61.3$ mHa on average against $3.8$ mHa for PNOF5. What this
experiment establishes is that the model is not simply reproducing PNOF5, since
without the pairing scheme it reaches a genuinely different expression that
satisfies the trace exactly and the positivity to within $10^{-3}$ over most of the scan, yet pays for it in accuracy.

Our purpose here is not to propose a functional for general use, as any such claim would require a far broader set of systems than the five tested and further analysis regarding the variational stability of the found expressions. The present paper instead presents a proof of concept for implementing both SR and LLM-guided searches toward the digital discovery of NOFs. The searches explore a restricted space by construction: the three cumulant channels of Eq.~\eqref{eq:jkl} and pairs within one subspace, leaving every element outside that ansatz at its mean-field value and setting the accuracy reported above.
With the developed methodologies, physically motivated extensions can be addressed as changes in search specifications without modifying the underlying search strategy. Importantly, one such extension is including non-JKL terms, whose dependence on the occupations is still not elucidated~\cite{non-JKL}, and is a primary target for future work. As shown in Section \ref{sec:non-JKL}, the energy contributions from these terms are significant across the PES. Furthermore, such a search becomes increasingly difficult because, even if the terms with the highest energy contributions are recovered, there is no guarantee that the resulting 2-RDM expression is physical, meaning we can still obtain a non-SDP matrix. Other objectives, such as including inter-subspace pairs \cite{GNOF,GNOFm} and considering asymptotic behaviors and energy objectives directly \cite{Rick4index}, are all reachable with the machinery developed with both SyNOF and CORDEL, at a higher computational cost and potentially larger search campaigns.



\section{Conclusions}
In this work, we demonstrated two physics-constrained interpretable-AI workflows for the discovery of NO functionals: CORDEL, an LLM-guided program search in which the conditions are written into the evaluator, and SyNOF, a symbolic-regression protocol. On \ce{H2},
\ce{(H2)2}, \ce{LiH} and \ce{Li2} both return the same three expressions, Eq.~\eqref{eq:recovered}, which are those of PNOF5, with reconstructed energies deviating from the reference by $2.5\times10^{-12}$, $7.4\times10^{-4}$, $1.94$ and $0.37$~mHa in the mean. No reference functional entered the objective, the prompt, or the initialization of either search, and the two protocols share neither code paths, operator sets, nor proposal mechanisms, so the agreement establishes that the recovered form is supported by the reference 2-RDMs themselves.

The accuracy of the reconstruction follows the completeness of the ansatz rather than the quality of the search. For \ce{H2} the cumulant of a two-electron singlet is supported entirely on the $f_J$, $f_K$, $f_L$ channels and the energy is exact to $2.5\times10^{-12}$~mHa; for \ce{LiH} the restriction to those channels, the analytic diagonal and the neglect of inter-subspace pairs act together, and the error reaches $17.7$~mHa at $0.5$~\AA. A seniority-zero reference, for which the first two restrictions are exact, isolates the third and puts the cost of the independent-pair restriction at $0.37$~mHa. 

While our approaches focused on discovering JKL-type functionals and establishing new methodologies for interpretable digital discovery of functional forms with physical constraints, we highlight the importance of future developments for non-JKL contributions towards chemically accurate energy recovery with NOFT. Such an extension is not trivial, as the number of functions to be learned increases and fixed pairing schemes fail to recover such structures. Furthermore, including the correct asymptotic behavior for each fragment's spin in the dissociation limit \cite{Rick4index} as part of the functional search can provide physically grounded restrictions beyond $(p,q)$-positivity and trace conditions in both CORDEL and SyNOF. In particular, CORDEL is especially well suited for such extensions, as its LLM-based search strategy can incorporate these conditions simply, reducing engineering effort. 


\begin{figure*}
    \centering
    \includegraphics[
        width=\textwidth,
        height=0.9\textheight,
        keepaspectratio
    ]{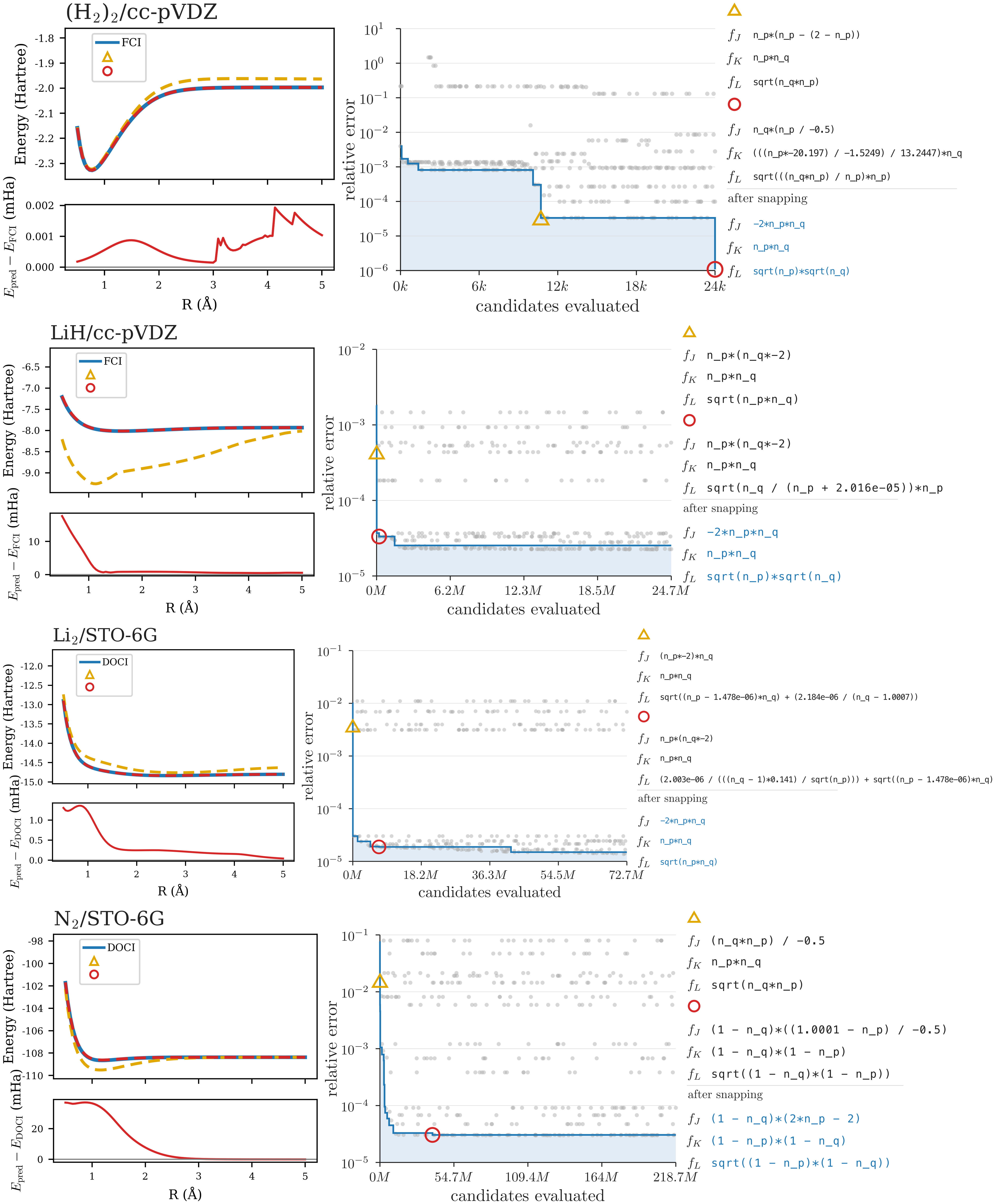}
    \caption{SyNOF search and reconstruction for \ce{(H2)2}/cc-pVDZ,\ce{LiH}/cc-pVDZ, \ce{Li2}/STO-6G and \ce{N2}/STO-6G. The search panels give the loss of the best expression at each complexity (grey) and the best over all complexities (blue), against the number of expression evaluations counted in units of a full pass over the data set.}
    \label{fig:h4_lih_synof}
\end{figure*}

\section{Acknowledgements}
This research was partly enabled by support from the Digital Research Alliance of Canada and NSERC Discovery Grant No. RGPIN-2024-06594. This research was partly enabled by Compute Ontario (computeontario.ca) and the Digital Research Alliance of Canada (alliancecan.ca) support. 


\clearpage
\newpage
\section{Supplementary Information}\label{sec:SI}
\subsection{A CORDEL prompt}\label{sec:si-prompt}

Figure~\ref{fig:si-prompt} reproduces the first prompt of a search and one of the four replies it drew. The prompt is assembled from the evolved function alone: the specification, the evaluator and the targets never reach the model. Each program carries its own evaluation in its docstring, and it is that record which the model reads in order to propose the next version. 
\begin{figure}[!h]
\begin{promptbox}
\clabel{Prompt}
\csub{Parent program and the evaluation it received}
\begin{lstlisting}[style=cordel]
def g_v0(a: np.ndarray, b: np.ndarray,
         params: np.ndarray) -> tuple:
    """score=-0.0009724  output errors=[0.0018, 0.0018,
    0.0059]  trace error=0.00027
    negative eigenvalue=0  fitted params=[-2.064, 1.023,
    1.032, 1.023, 1]"""
    return (params[0] * (a * b) ** params[1],
            params[2] * (a * b) ** params[3],
            params[4] * (a * b) ** 0.5)
\end{lstlisting}
\csub{Signature the model must complete}
\begin{lstlisting}[style=cordel]
def g_v1(a: np.ndarray, b: np.ndarray,
         params: np.ndarray) -> tuple:
    """Improved version of `g_v0`. Vectorized function of
    arrays a, b in [0, 1] with a >= b, returning a tuple of
    three arrays of the same shape. Scored by relative error
    against three hidden targets plus an inequality penalty;
    params[0..4] are fitted automatically. All three targets
    vanish as a*b goes to zero. Fractional powers are worth
    trying. Guard divisions and roots (e.g.
    np.sqrt(np.maximum(a * b, 0.0)))."""
\end{lstlisting}
\end{promptbox}


\begin{replybox}
\clabel{Reply (one of four samples)}
\csub{Diagnosis}
{\small The largest error is in the third output, which suggests the current
form may not capture its behavior well. The fitted parameters indicate that
the first two outputs are dominated by linear terms (\texttt{params[1]}
$\approx$ 1, \texttt{params[3]} $\approx$ 1), while the third uses a square
root (\texttt{params[4]} = 1). To improve accuracy, I'll modify the third
output to use a more flexible fractional power instead of fixed 0.5, allowing
the model to learn the optimal exponent.\par}
\csub{Program}
\begin{lstlisting}[style=cordel]
def g_v1(a: np.ndarray, b: np.ndarray,
    params: np.ndarray) -> tuple:
    return (params[0] * (a * b) ** params[1],
            params[2] * (a * b) ** params[3],
            params[4] * (a * b) ** params[1])
\end{lstlisting}
\end{replybox}
\caption{A CORDEL prompt (upper) and one of the four replies it drew (lower),
verbatim from the N$_2$/STO-6G search.}
\label{fig:si-prompt}
\end{figure}
\subsection{Element-wise SyNOF}
\label{sec:si-elementwise}
For SyNOF, we considered an approach where the individual matrix elements are learned. This approach scales poorly; however, it tests the SR protocol and can reconstruct the energy of the tested systems to sub-chemical accuracy. In this setting, the function to learn is the following for each matrix element
\begin{equation}
   \Gamma_{pq,rs}(R) \approx f_{pqrs}\!\left(\mathbf{n}(R)\right)
\end{equation}
and for the overall 2-RDM
\begin{equation}
    \Gamma_{SyNOF} = F(\mathbf{n}).
\end{equation}
The exact function $F(\mathbf{n})$ should satisfy the symmetry, trace, and semidefinite-positive conditions of the 2-RDM. To reduce the number of simultaneous SR processes, we reduce the number of matrix elements to learn through the SR protocol by enforcing the symmetry of the 2-RDM. The trace and SDP conditions are not imposed during the search; they are just verified after reconstructing $\Gamma$. This is one of the main disadvantages of the element-wise protocol, besides scaling. Here the loss function uses Mean Squared Error (MSE) loss, as in the standard SR protocol. The remaining restrictions can be enforced via a custom loss function as discussed in the main text. 
\begin{figure}[h!]
    \centering
    \includegraphics[width=0.83\linewidth]{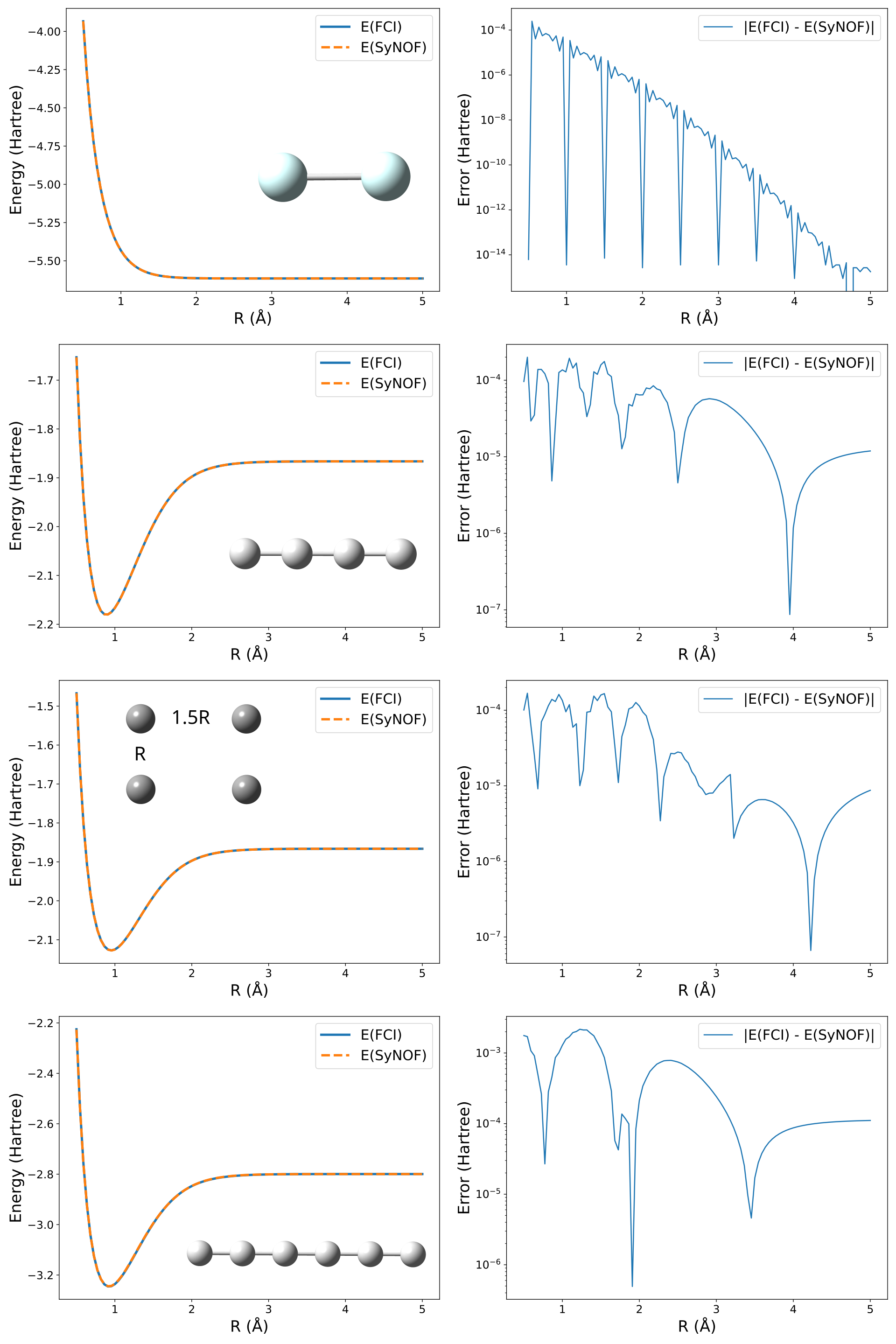}
    \caption{SyNOF obtained energies from an element-wise fit for \ce{He2}, \ce{H4}, \ce{H4} in a rectangular array and \ce{H6}. All molecules using minimal basis set. }
    \label{fig:Elementwise}
\end{figure}

Having an individual expression for each matrix element obscures generalization, making this pathway a less useful version of the learning strategies presented in the main text. Despite achieving remarkable energies, as shown in Fig. \ref{fig:Elementwise}, the resulting expressions are not directly generalizable, making the block-wise protocol the preferable learning strategy. Moreover, we found that, even with the exact occupation numbers from FCI, the resulting 2-RDM was not semidefinite-positive across the PES. The performance of the element-wise version of SyNOF is expected. Since each unique element is learned independently, this version amounts to fitting several curves with no additional information about the matrix structure.
\onecolumngrid
\subsection{Expressions as returned by the searches}
\label{sec:si-raw}
Eq.~\eqref{eq:recovered} is the result of snapping the fitted constants and
simplifying. Tables~\ref{tab:si-raw-cordel} and~\ref{tab:si-raw-synof} give
the expressions as the two searches returned them, before either step.


\captionof{table}{Expressions returned by CORDEL, with the constants as fitted and
before snapping.}
\label{tab:si-raw-cordel}
\renewcommand{\arraystretch}{1.25}
\begin{ruledtabular}
\begin{tabular}{ccl}
System & Channel & Expression \\
\hline
\multirow{3}{*}{\shortstack{\ce{H2}/cc-pVDZ\\candidate 65}}
 & $f_J$ & \(-2.0\,(n_p n_q)^{1.0}\) \\
 & $f_K$ & \(1.0\,n_p^{1.0} n_q^{1.0}\) \\
 & $f_L$ & \(1.0\,n_p^{0.5} n_q^{0.5}\) \\
\hline
\multirow{3}{*}{\shortstack{\ce{(H2)2}/cc-pVDZ\\candidate 229}}
 & $f_J$ & \(-2.0\,(n_p n_q)^{1.0}\) \\
 & $f_K$ & \(5.13222\times10^{-7}\,(n_p+n_q)^{214.0455} + 1.0\,(n_p n_q)^{1.0}\) \\
 & $f_L$ & \(1.0\,\sqrt{n_p n_q}\) \\
\hline
\multirow{3}{*}{\shortstack{\ce{LiH}/cc-pVDZ\\candidate 477}}
 & $f_J$ & \(-2.00001\,(n_p n_q)^{1.00001}\left[1 - 3.64816\times10^{-6}\left(n_p/n_q - 1\right)\right]\) \\
 & $f_K$ & \((n_p n_q)^{1.00001}\) \\
 & $f_L$ & \(n_p^{0.49974} n_q^{0.50046}\) \\
\hline
\multirow{3}{*}{\shortstack{\ce{Li2}/STO-6G\\candidate 440}}
 & $f_J$ & \(-2.00004\,(n_p n_q)^{1.00002}\) \\
 & $f_K$ & \(1.00002\,(n_p n_q)^{1.00002}\) \\
 & $f_L$ & \(0.99994\,\sqrt{n_p n_q} + 1.25428\times10^{-4}\,(n_p n_q)^{1.00002}\) \\
\hline
\multirow{3}{*}{\shortstack{\ce{N2}/STO-6G\\candidate 822}}
 & $f_J$ & \(-2.06306\,(n_p n_q)^{1.0224}\) \\
 & $f_K$ & \(1.00001\,(n_p n_q)^{1.0000}\) \\
 & $f_L$ & \(1.38101\,(n_p n_q)^{0.58734\,(1 + n_p n_q)}\) \\
\hline
 \multirow{3}{*}{\shortstack{\ce{N2}/STO-6G\\Claude Sonnet 5\\candidate 907}}
 & $f_J$ & \(-2.0\,(n_p n_q)^{-0.0141}\left[(1-n_p)(1-n_q)\right]^{1.0141} e^{-1.2533\times10^{-4}(n_p-n_q)}\) \\
 & $f_K$ & \((n_p n_q)^{-0.0141}\left[(1-n_p)(1-n_q)\right]^{1.0141} e^{-1.2533\times10^{-4}(n_p-n_q)}\) \\
 & $f_L$ & \((n_p n_q)^{-0.0141}\left[(1-n_p)(1-n_q)\right]^{0.5141} e^{-1.2533\times10^{-4}(n_p-n_q)}\) \\
 \hline
 \multirow{3}{*}{\shortstack{\ce{N2}/STO-6G\\Claude Opus 5.5\\candidate 354}}
 & $f_J$ & \(-\tfrac{1}{9}\left[n_p(1-n_p)+n_q(1-n_q)\right]\) \\
 & $f_K$ & \(n_p n_q+\Delta_{pq}\tanh\!\left(-0.2883-398.6667\,\sqrt{n_p(1-n_p)n_q(1-n_q)}\big/n_p n_q\right),\ \Delta_{pq}=\max\!\left(2n_pn_q+f_J,0\right)\) \\
 & $f_L$ & \(\mathrm{clip}\!\left(1031.6558\left(n_p n_q\right)^{0.9608},\; \mp\sqrt{n_p n_q}\right)\) \\
\end{tabular}
\end{ruledtabular}

\clearpage
\captionof{table}{Expressions returned by SyNOF, before snapping and simplification.}
\label{tab:si-raw-synof}
\renewcommand{\arraystretch}{1.25}
\begin{ruledtabular}
\begin{tabular}{ccl}
System & Channel & Expression \\
\hline
\multirow{3}{*}{\ce{H2}/cc-pVDZ}
 & $f_J$ & \(n_p n_q / (-0.5)\) \\
 & $f_K$ & \(n_p n_q\) \\
 & $f_L$ & \(\sqrt{n_q}\sqrt{n_p}\) \\
\hline
\multirow{3}{*}{\ce{(H2)2}/cc-pVDZ}
 & $f_J$ & \(n_q\,[\,n_p / (-0.5)\,]\) \\
 & $f_K$ & \(\left[\left(n_p \times (-20.19699)\right) / (-1.52491)\right] / 13.24469\; n_q\) \\
 & $f_L$ & \(\sqrt{\left[(n_q n_p)/n_p\right] n_p}\) \\
\hline
\multirow{3}{*}{\ce{LiH}/cc-pVDZ}
 & $f_J$ & \(n_p\,(n_q \times -1.99998)\) \\
 & $f_K$ & \(n_p n_q\) \\
 & $f_L$ & \(\sqrt{n_q / (n_p + 2.0158\times10^{-5})}\; n_p\) \\
\hline
\multirow{3}{*}{\ce{Li2}/STO-6G}
 & $f_J$ & \(n_p\,(n_q \times -1.99998)\) \\
 & $f_K$ & \(n_p n_q\) \\
 & $f_L$ & \(2.00317\times10^{-6} \big/ \left\{\left[(n_q - 1.00001)\times 0.14096\right]/\sqrt{n_p}\right\} + \sqrt{(n_p - 1.47841\times10^{-6})\, n_q}\) \\
\hline
\multirow{3}{*}{\ce{N2}/STO-6G}
 & $f_J$ & \((0.99997 - n_q)(1.00007 - n_p) / (-0.50004)\) \\
 & $f_K$ & \((0.99996 - n_q)(1.00004 - n_p)\) \\
 & $f_L$ & \(\sqrt{(0.99998 - n_q)(1.00002 - n_p)}\) \\
\end{tabular}
\end{ruledtabular}

\subsection{Exact non-JKL energy contributions}\label{sec:non-JKL}

\begin{figure}[h!]
    \centering
    \begin{minipage}{0.7\linewidth}
        \raggedright

        \textbf{a)}\par
        \includegraphics[width=\linewidth]{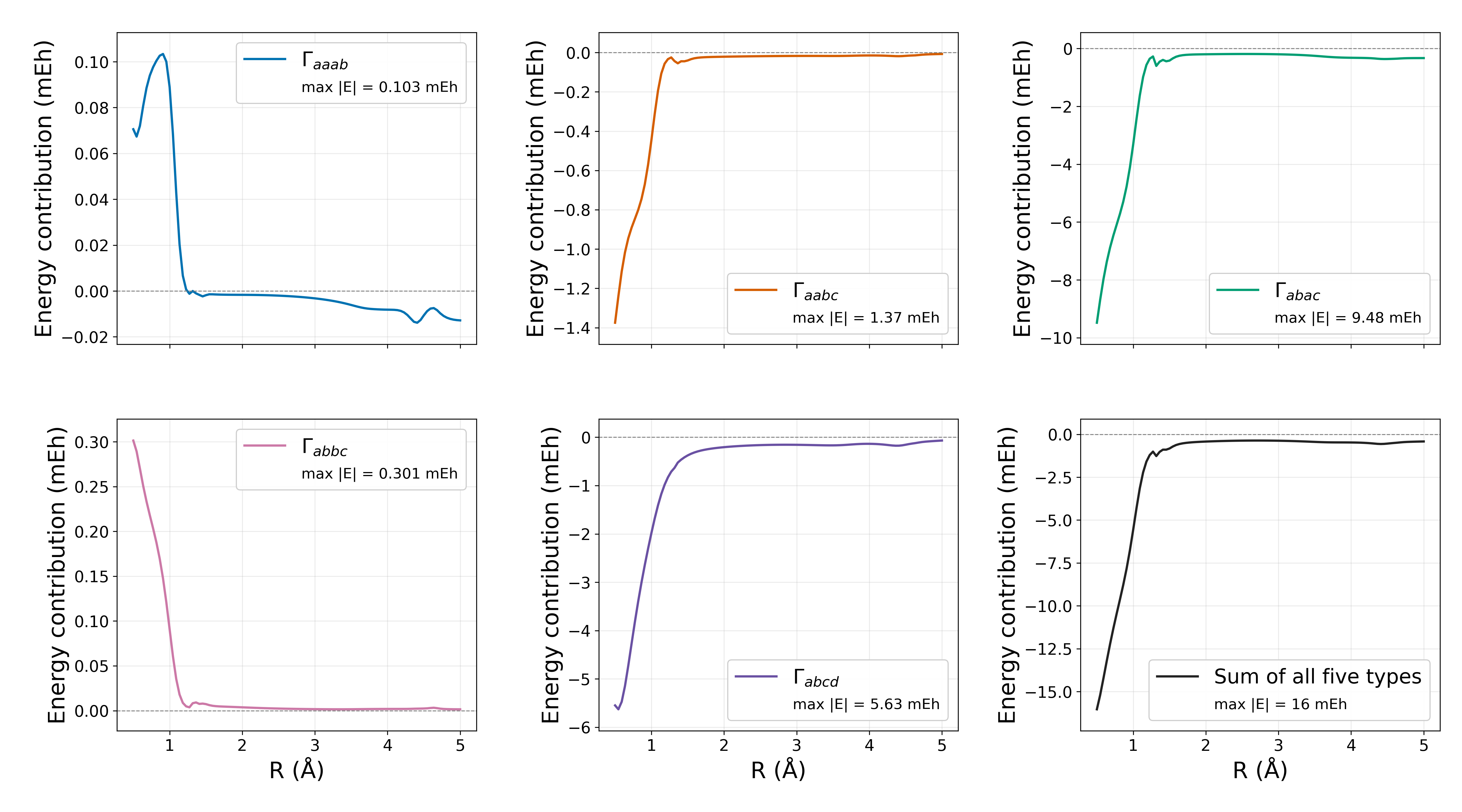}


        \textbf{b)}\par
        \includegraphics[width=\linewidth]{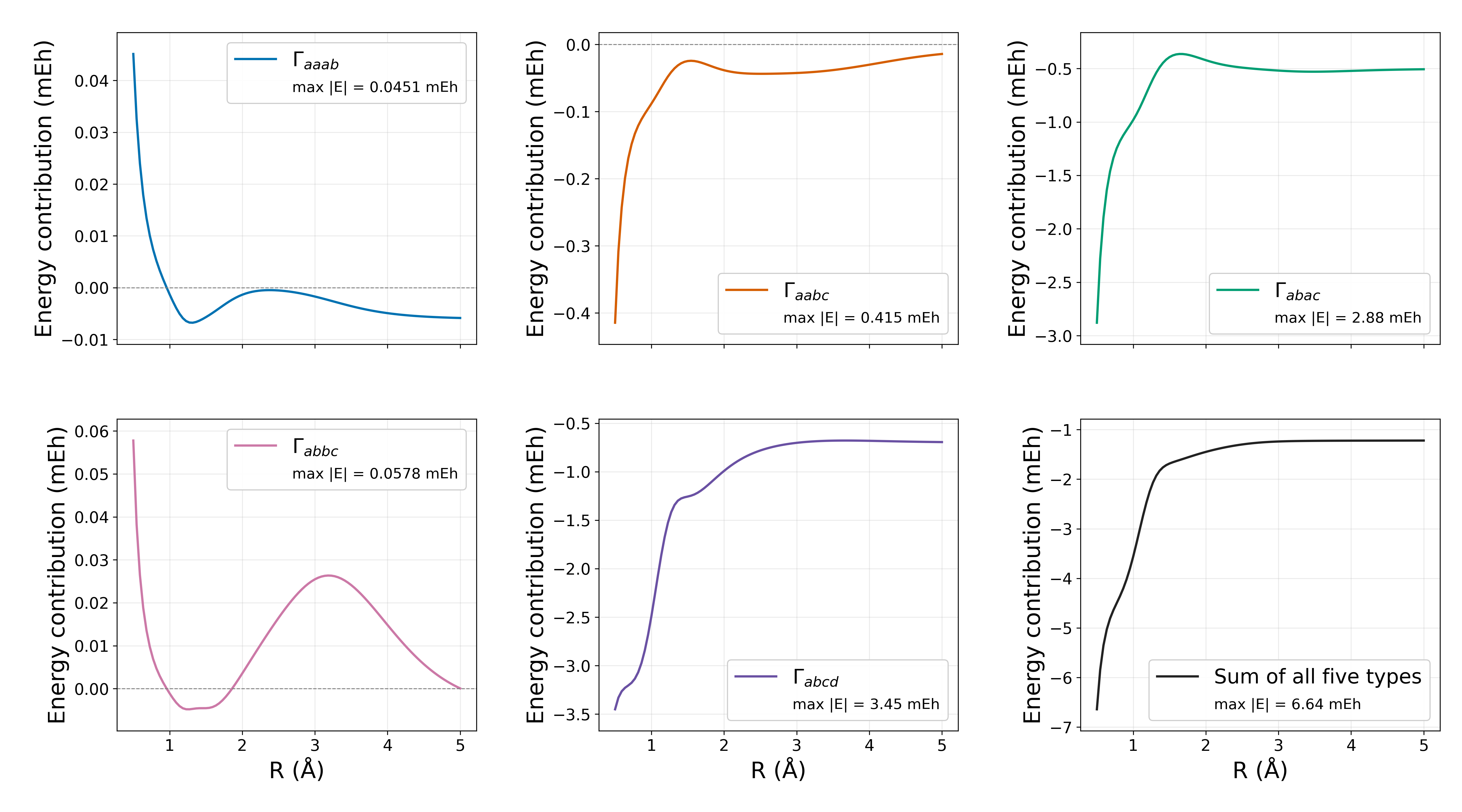}


        \textbf{c)}\par
        \includegraphics[width=\linewidth]{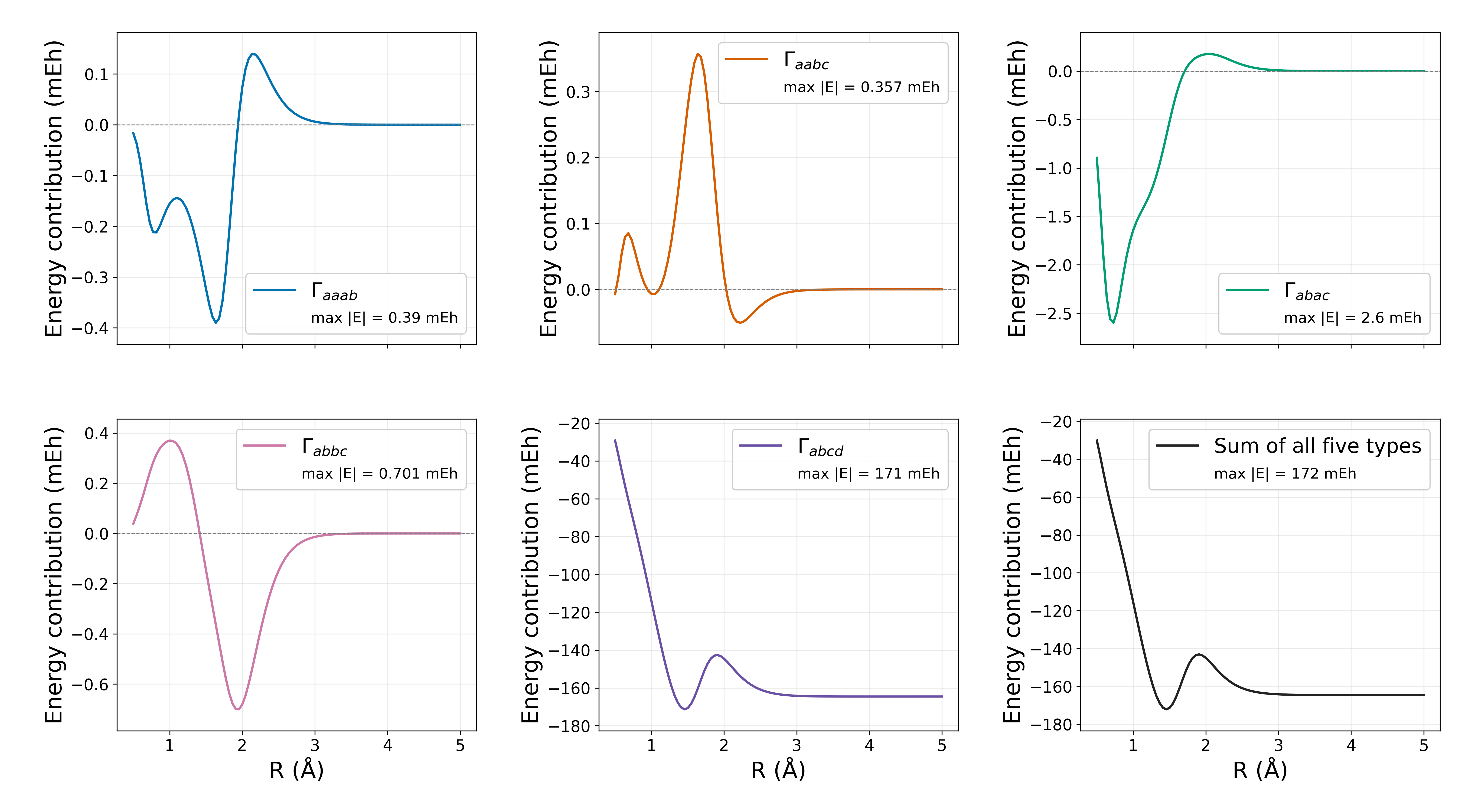}
    \end{minipage}

    \caption{FCI non-JKL contributions for a) \ce{LiH} using the cc-pVDZ basis set, b) \ce{Li2}, and c) \ce{N2} with the STO-6G basis set.}
    \label{fig:nonjkl_type_contributions}
\end{figure}

While the SyNOF and CORDEL searches are limited to JKL-type functionals, it is important to establish the relevance of non-JKL contributions towards chemically accurate energy recovery. We present in Fig. \ref{fig:nonjkl_type_contributions} the FCI energy contributions for each non-JKL term type on the 2-RDM for a) \ce{LiH}, b) \ce{Li2} and c) \ce{N2}. \ce{LiH} uses the cc-pVDZ basis set while \ce{Li2} and \ce{N2} use STO-6G. We differentiate five types of non-JKL terms, namely $\Gamma_{aaab}$, $\Gamma_{aabc}$, $\Gamma_{abac}$, $\Gamma_{abbc}$ and $\Gamma_{abcd}$. For \ce{LiH}, the maximum energy contribution of the non-JKL part is 16 mEh, with the largest contributions near the strongly repulsive regime and near the equilibrium geometries, where dynamic correlation becomes more important. In this case, the $\Gamma_{abac}$ and $\Gamma_{abcd}$ provide the largest energy corrections, reaching 9.58 mEh and 5.63 mEh, respectively. For \ce{Li2} and \ce{N2} the term that contributes the most is $\Gamma_{abcd}$, followed by the $\Gamma_{abac}$. \ce{Li2} has non-JKL-type contributions in the range of mEh, with a maximum correction of 6.63 mEh. For \ce{N2}, the $\Gamma_{abcd}$ contribution dramatically affects the energy, reaching 171 mEh and becoming the dominant term in the energy corrections. While in terms of energy, the $\Gamma_{abcd}$ and $\Gamma_{abac}$ terms are the most relevant, a functional focused solely on these terms is not enough. The structure provided by the remaining non-JKL contributions is still necessary to recover the necessary conditions for N-representability; e.g., if we include only JKL-terms, $\Gamma_{abcd}$ and $\Gamma_{abac}$ in the 2-RDM, neglecting the other terms, the resulting 2-RDM can achieve sub-mEh energy errors while being no longer SDP.\\

These intertwined effects make the discovery through interpretable AI of beyond JKL-type functionals a non-trivial task. However, the methods developed here can be extended to efficiently evaluate and discover such quantities, making this a desirable target for future work. Additional constraints, enforcing the correct behavior in the dissociation limit of fragment spins and delocalization indices \cite{Rick4index}, can be included, providing a physically grounded restriction beyond p,q-positivity and trace conditions. 

\clearpage
\twocolumngrid

\bibliography{ref}

\begin{thebibliography}{10}

\bibitem{makke2024interpretable}
Nour Makke and Sanjay Chawla.
\newblock Interpretable scientific discovery with symbolic regression: a review.
\newblock {\em Artificial Intelligence Review}, 57(1):2, 2024.

\bibitem{ramos2025review}
Mayk~Caldas Ramos, Christopher~J Collison, and Andrew~D White.
\newblock A review of large language models and autonomous agents in chemistry.
\newblock {\em Chemical science}, 16(6):2514--2572, 2025.

\bibitem{romera2024mathematical}
Bernardino Romera-Paredes, Mohammadamin Barekatain, Alexander Novikov, Matej Balog, M~Pawan Kumar, Emilien Dupont, Francisco~JR Ruiz, Jordan~S Ellenberg, Pengming Wang, Omar Fawzi, et~al.
\newblock Mathematical discoveries from program search with large language models.
\newblock {\em Nature}, 625(7995):468--475, 2024.

\bibitem{novikov2025alphaevolve}
Alexander Novikov, Ng{\^a}n V{\~u}, Marvin Eisenberger, Emilien Dupont, Po-Sen Huang, Adam~Zsolt Wagner, Sergey Shirobokov, Borislav Kozlovskii, Francisco~JR Ruiz, Abbas Mehrabian, et~al.
\newblock Alphaevolve: A coding agent for scientific and algorithmic discovery.
\newblock {\em arXiv preprint arXiv:2506.13131}, 2025.

\bibitem{liu2024evolution}
Fei Liu, Xialiang Tong, Mingxuan Yuan, Xi~Lin, Fu~Luo, Zhenkun Wang, Zhichao Lu, and Qingfu Zhang.
\newblock Evolution of heuristics: Towards efficient automatic algorithm design using large language model.
\newblock {\em arXiv preprint arXiv:2401.02051}, 2024.

\bibitem{zou2025agente}
Yunheng Zou, Austin~H Cheng, Abdulrahman Aldossary, Jiaru Bai, Shi~Xuan Leong, Jorge~Arturo Campos-Gonzalez-Angulo, Changhyeok Choi, Cher~Tian Ser, Gary Tom, Andrew Wang, et~al.
\newblock El agente: An autonomous agent for quantum chemistry.
\newblock {\em Matter}, 8(7), 2025.

\bibitem{m2024augmenting}
Andres M.~Bran, Sam Cox, Oliver Schilter, Carlo Baldassari, Andrew~D White, and Philippe Schwaller.
\newblock Augmenting large language models with chemistry tools.
\newblock {\em Nature machine intelligence}, 6(5):525--535, 2024.

\bibitem{boiko2023autonomous}
Daniil~A Boiko, Robert MacKnight, Ben Kline, and Gabe Gomes.
\newblock Autonomous chemical research with large language models.
\newblock {\em Nature}, 624(7992):570--578, 2023.

\bibitem{wan2025loongflow}
Chunhui Wan, Xunan Dai, Zhuo Wang, Minglei Li, Yanpeng Wang, Yinan Mao, Yu~Lan, and Zhiwen Xiao.
\newblock Loongflow: Directed evolutionary search via a cognitive plan-execute-summarize paradigm.
\newblock {\em arXiv preprint arXiv:2512.24077}, 2025.

\bibitem{georgiev2025mathematical}
Bogdan Georgiev, Javier G{\'o}mez-Serrano, Terence Tao, and Adam~Zsolt Wagner.
\newblock Mathematical exploration and discovery at scale.
\newblock {\em arXiv preprint arXiv:2511.02864}, 2025.

\bibitem{Gastegger2019}
Michael Gastegger, Leticia Gonz{\'a}lez, and Philipp Marquetand.
\newblock Exploring density functional subspaces with genetic algorithms.
\newblock {\em Monatshefte f{\"u}r Chemie -- Chemical Monthly}, 150(2):173--182, 2019.

\bibitem{SymbolicDFT}
He~Ma, Arunachalam Narayanaswamy, Patrick Riley, and Li~Li.
\newblock Evolving symbolic density functionals.
\newblock {\em Science Advances}, 8(36):eabq0279, 2022.

\bibitem{riedmiller2026parametrisation}
Andreas Riedmiller and Johannes Neugebauer.
\newblock Parametrisation of the homogeneous electron gas via symbolic regression.
\newblock {\em Molecular Physics}, 124(7-8):e2571679, 2026.

\bibitem{kono2026improving}
Takahiro Kono, Souta Miyamoto, Taichi Masuda, and Katsuaki Tanabe.
\newblock Improving dft-predicted band gaps by symbolic regression for semiconductor materials discovery.
\newblock {\em Computational Materials Science}, 263:114463, 2026.

\bibitem{pant2026electron}
Nick Pant, Viet-Anh Ha, Donghwan Kim, and Feliciano Giustino.
\newblock Electron correlation in semiconductors and insulators via symbolic regression.
\newblock {\em Physical Review B}, 114(10):105112, 2026.

\bibitem{mitchell2024kinetic}
Michael A.~J. Mitchell, Teresa Del Aguila~Ferrandis, and Stefano Sanvito.
\newblock 1d kinetic energy density functionals learned with symbolic regression.
\newblock 2024.

\bibitem{rodriguez2024physics}
Juan~I. Rodríguez and Ulises~A. Vergara-Beltrán.
\newblock Physics-inspired evolutionary machine learning method: From the schrödinger equation to an orbital-free-dft kinetic energy functional.
\newblock {\em The Journal of Physical Chemistry A}, 128(40):8787--8794, 2024.

\bibitem{mitchell2026benefits}
Michael~AJ Mitchell, Teresa Del Aguila~Ferrandis, and Stefano Sanvito.
\newblock Benefits and pitfalls of symbolic regression as a tool to learn kinetic-energy density functionals.
\newblock {\em APL Computational Physics}, 2(2), 2026.

\bibitem{hernandez2019fast}
Alberto Hernandez, Adarsh Balasubramanian, Fenglin Yuan, Simon~AM Mason, and Tim Mueller.
\newblock Fast, accurate, and transferable many-body interatomic potentials by symbolic regression.
\newblock {\em npj Computational Materials}, 5(1):112, 2019.

\bibitem{hernandez2023generalizability}
Alberto Hernandez and Tim Mueller.
\newblock Generalizability of functional forms for interatomic potential models discovered by symbolic regression.
\newblock {\em Physical Review Materials}, 7(5):053804, 2023.

\bibitem{burlacu2023symbolic}
Bogdan Burlacu, Michael Kommenda, Gabriel Kronberger, Stephan~M Winkler, and Michael Affenzeller.
\newblock Symbolic regression in materials science: Discovering interatomic potentials from data.
\newblock In {\em Genetic Programming Theory and Practice XIX}, pages 1--30. Springer, 2023.

\bibitem{duston2026agentic}
Titouan Duston, Jiashu Liang, Yuanheng Wang, Weihao Gao, Xuelan Wen, Nan Sheng, Weiluo Ren, Yang Sun, and Yixiao Chen.
\newblock Agentic discovery of exchange-correlation density functionals.
\newblock {\em arXiv preprint arXiv:2605.05460}, 2026.

\bibitem{adhikari2026agentic}
Santosh Adhikari, Kelsey~A Parker, Etinosa Osaro, Swagata Roy, and Dario Rocca.
\newblock Agentic ai for density-functional development: Revisiting r2scan.
\newblock {\em arXiv preprint arXiv:2609.19419}, 2026.

\bibitem{hagai2026llm}
Masaya Hagai, Yuta Suzuki, Tomoya Murata, Shuhei Kurita, and Masaki Adachi.
\newblock Llm-guided test-time discovery of quantum-chemical approximation algorithms.
\newblock {\em arXiv preprint arXiv:2606.20729}, 2026.

\bibitem{teale2022dft}
Andrew~M Teale, Trygve Helgaker, Andreas Savin, Carlo Adamo, B{\'a}lint Aradi, Alexei~V Arbuznikov, Paul~W Ayers, Evert~Jan Baerends, Vincenzo Barone, Patrizia Calaminici, et~al.
\newblock Dft exchange: sharing perspectives on the workhorse of quantum chemistry and materials science.
\newblock {\em Physical chemistry chemical physics}, 24(47):28700--28781, 2022.

\bibitem{cohen2012challenges}
Aron~J. Cohen, Paula Mori-S{\'a}nchez, and Weitao Yang.
\newblock Challenges for density functional theory.
\newblock {\em Chemical Reviews}, 112(1):289--320, 2012.

\bibitem{wang2024correlation}
Yizhen Wang, Zihan Lin, Runhai Ouyang, Bin Jiang, Igor~Ying Zhang, and Xin Xu.
\newblock Toward efficient and unified treatment of static and dynamic correlations in generalized {Kohn--Sham} density functional theory.
\newblock {\em JACS Au}, 4(8):3205--3216, 2024.

\bibitem{mentel2014density}
{\L}M~Mentel, R~Van~Meer, OV~Gritsenko, and EJ~Baerends.
\newblock The density matrix functional approach to electron correlation: Dynamic and nondynamic correlation along the full dissociation coordinate.
\newblock {\em The Journal of Chemical Physics}, 140(21), 2014.

\bibitem{PureNrep2RDM}
David~A. Mazziotti.
\newblock Pure-$n$-representability conditions of two-fermion reduced density matrices.
\newblock {\em Phys. Rev. A}, 94:032516, Sep 2016.

\bibitem{CompleteNRepConditions}
David~A. Mazziotti.
\newblock Structure of fermionic density matrices: Complete $n$-representability conditions.
\newblock {\em Phys. Rev. Lett.}, 108:263002, Jun 2012.

\bibitem{PirisNOF}
Mario Piris.
\newblock A new approach for the two-electron cumulant in natural orbital functional theory.
\newblock {\em International Journal of Quantum Chemistry}, 106(5):1093--1104, 2006.

\bibitem{RDMFTBookPernal2016}
Katarzyna Pernal and Klaas J.~H. Giesbertz.
\newblock {\em Reduced Density Matrix Functional Theory (RDMFT) and Linear Response Time-Dependent RDMFT (TD-RDMFT)}, pages 125--183.
\newblock Springer International Publishing, Cham, 2016.

\bibitem{mazziottiBookRDM}
D.A. Mazziotti and S.A. Rice.
\newblock {\em Reduced-Density-Matrix Mechanics: With Application to Many-Electron Atoms and Molecules, Volume 134}.
\newblock Advances in Chemical Physics. Wiley, 2007.

\bibitem{QMBTfrom2RDM_Mazzioti}
David~A. Mazziotti.
\newblock Quantum many-body theory from a solution of the $n$-representability problem.
\newblock {\em Phys. Rev. Lett.}, 130:153001, Apr 2023.

\bibitem{ContractedSchro}
David~A. Mazziotti.
\newblock Contracted schr\"odinger equation: Determining quantum energies and two-particle density matrices without wave functions.
\newblock {\em Phys. Rev. A}, 57:4219--4234, Jun 1998.

\bibitem{EfficientComp2RDM}
Jeremy~P. Coe, Andr{\'e}s Moreno~Carrascosa, Mats Simmermacher, Adam Kirrander, and Martin~J. Paterson.
\newblock Efficient computation of two-electron reduced density matrices via selected configuration interaction.
\newblock {\em Journal of Chemical Theory and Computation}, 18(11):6690--6699, 2022.
\newblock PMID: 36198067.

\bibitem{RealizationQChemSemidefiniteProg}
David~A. Mazziotti.
\newblock Realization of quantum chemistry without wave functions through first-order semidefinite programming.
\newblock {\em Phys. Rev. Lett.}, 93:213001, Nov 2004.

\bibitem{T1T2}
R.~M. Erdahl.
\newblock Representability.
\newblock {\em International Journal of Quantum Chemistry}, 13(6):697--718, 1978.

\bibitem{BenchmarkRDMFT}
Mauricio Rodríguez-Mayorga, Eloy Ramos-Cordoba, Mireia Via-Nadal, Mario Piris, and Eduard Matito.
\newblock Comprehensive benchmarking of density matrix functional approximations.
\newblock {\em Phys. Chem. Chem. Phys.}, 19:24029--24041, 2017.

\bibitem{PirisGlobalMethod}
Mario Piris.
\newblock Global method for electron correlation.
\newblock {\em Phys. Rev. Lett.}, 119:063002, Aug 2017.

\bibitem{donof}
Mario Piris and Ion Mitxelena.
\newblock Donof: An open-source implementation of natural-orbital-functional-based methods for quantum chemistry.
\newblock {\em Computer Physics Communications}, 259:107651, 2021.

\bibitem{softmaxoccnumb:jcp:2024}
Lizeth Franco, Iván~A. Bonfil-Rivera, Juan~Felipe Huan Lew-Yee, Mario Piris, Jorge M.~del Campo, and Rodrigo~A. Vargas-Hernández.
\newblock Softmax parameterization of the occupation numbers for natural orbital functionals based on electron pairing approaches.
\newblock {\em The Journal of Chemical Physics}, 160(24):244107, 06 2024.

\bibitem{OrbOptimization}
M.~Piris and J.~M. Ugalde.
\newblock Iterative diagonalization for orbital optimization in natural orbital functional theory.
\newblock {\em Journal of Computational Chemistry}, 30(13):2078--2086, 2009.

\bibitem{FelipePairingScheme}
Élodie Boutou, Juan Felipe~Huan Lew-Yee, Jose~Maria Mercero, and Mario Piris.
\newblock Enhancing the computational efficiency of the donof program through a new orbital sorting scheme, 2025.

\bibitem{PNOF5equivAPSG}
Katarzyna Pernal.
\newblock The equivalence of the piris natural orbital functional 5 (pnof5) and the antisymmetrized product of strongly orthogonal geminal theory.
\newblock {\em Computational and Theoretical Chemistry}, 1003:127--129, 2013.

\bibitem{non-JKL}
R.~van Meer, O.~V. Gritsenko, and E.~J. Baerends.
\newblock A non-jkl density matrix functional for intergeminal correlation between closed-shell geminals from analysis of natural orbital configuration interaction expansions.
\newblock {\em The Journal of Chemical Physics}, 148(10):104102, 03 2018.

\bibitem{JKonly}
Christian Kollmar.
\newblock The “jk-only” approximation in density matrix functional and wave function theory.
\newblock {\em The Journal of Chemical Physics}, 121(23):11581--11586, 12 2004.

\bibitem{JKPernal}
Katarzyna Pernal and Jerzy Cioslowski.
\newblock Phase dilemma in density matrix functional theory.
\newblock {\em The Journal of Chemical Physics}, 120(13):5987--5992, 04 2004.

\bibitem{lehman2023evolution}
Joel Lehman, Jonathan Gordon, Shawn Jain, Kamal Ndousse, Cathy Yeh, and Kenneth~O Stanley.
\newblock Evolution through large models.
\newblock In {\em Handbook of evolutionary machine learning}, pages 331--366. Springer, 2023.

\bibitem{PySR}
Miles Cranmer.
\newblock Interpretable machine learning for science with pysr and symbolicregression.jl, 2023.

\bibitem{guimera2020bayesian}
Roger Guimer{\`a}, Ignasi Reichardt, Antoni Aguilar-Mogas, Francesco~A Massucci, Manuel Miranda, Jordi Pallar{\`e}s, and Marta Sales-Pardo.
\newblock A bayesian machine scientist to aid in the solution of challenging scientific problems.
\newblock {\em Science advances}, 6(5):eaav6971, 2020.

\bibitem{schmidt2009distilling}
Michael Schmidt and Hod Lipson.
\newblock Distilling free-form natural laws from experimental data.
\newblock {\em science}, 324(5923):81--85, 2009.

\bibitem{li2023gfn}
Sida Li, Ioana Marinescu, and Sebastian Musslick.
\newblock Gfn-sr: Symbolic regression with generative flow networks.
\newblock {\em arXiv preprint arXiv:2312.00396}, 2023.

\bibitem{GNOF}
Mario Piris.
\newblock Global natural orbital functional: Towards the complete description of the electron correlation.
\newblock {\em Phys. Rev. Lett.}, 127:233001, Dec 2021.

\bibitem{GNOFm}
Ion Mitxelena, Juan Felipe~Huan Lew-Yee, and Mario Piris.
\newblock 5- and 6‑membered rings: A natural orbital functional study.
\newblock {\em Journal of Chemical Theory and Computation}, 22(6):2799--2807, 03 2026.

\bibitem{Rick4index}
Valerii Chuiko, Paul~W. Ayers, and Eduard Matito.
\newblock Toward more accurate natural orbital functional approximations: Including 4-index cumulant contributions.
\newblock {\em The Journal of Chemical Physics}, 165(5):054105, 08 2026.

\end{thebibliography}
\bibliographystyle{unsrt}

\end{document}